\documentclass[journal]{IEEEtran}
\DeclareUnicodeCharacter{05F3}{'}
\DeclareUnicodeCharacter{2010}{-}
\usepackage{amsmath}
\usepackage{graphicx}
\usepackage{float}
\usepackage{booktabs}
\usepackage{array}
\usepackage{multirow}
\usepackage[table]{xcolor}
\usepackage{cite}
\usepackage{url}
\usepackage[hidelinks]{hyperref}
\usepackage{orcidlink}

\begin{document}

\title{Predicting Chess Puzzle Outcomes from Pre-Move EEG: Towards a Human Model of Multi-Step Problem Solving}

\author{Vladislav~Sukhorukov\,\orcidlink{0009-0004-0090-6117} and Gang~Li\,\orcidlink{0000-0002-5251-7445}%
\thanks{V. Sukhorukov and G. Li are with the University of Bath, Bath, UK (e-mail: vs814@bath.ac.uk; gl755@bath.ac.uk).}%
\thanks{Corresponding author: Gang Li.}}

\markboth{ArXiv Preprint}%
{Sukhorukov and Li: Predicting Chess Puzzle Outcomes from Pre-Move EEG}

\maketitle

\begin{abstract}
Understanding and predicting human performance during complex multi-step tasks remains a challenge for human-computer interaction. Chess provides a contained environment for investigating multi-step cognition, supported by prior theories of expertise and pattern recognition. Using pre-move EEG data from 21 participants completing 23 chess puzzles, our research extends previous chess expertise classification by developing an EEG-based model predicting individual puzzle outcomes, whilst incorporating intermediate-level players who blur separation boundaries, providing a more realistic analytical challenge. Two prediction models were developed: a Puzzle-agnostic model, achieving 70.7\% accuracy, and a Puzzle-informed model incorporating encoded puzzle features, achieving 73.5\%.
The importance of specific EEG patterns was defined by the novel combination of minimum redundancy maximum relevance, generalized linear mixed models (GLMM), and SHAP contribution analysis. While GLMM identified F3 and F4 as individually significant, contribution-based analyses revealed a broader distribution of important features, with a strong preference for T7-alpha activity. Furthermore, our proposed Difference features, representing changes between resting and task states, consistently outperformed Task-only features. The identified EEG patterns were interpreted alongside established chess theories to create a two-stage human model of puzzle-solving success, providing the foundation for a generalisable human model of multi-step cognition. Thereby, supporting future adaptive human-computer interaction systems capable of anticipating errors, automatic skill assessment and neurofeedback-enhanced performance. Data and code are available at \url{https://github.com/Vlversus/Predicting-Chess-Puzzle-Outcomes-from-Pre-Move-EEG}.
\end{abstract}


\section{Introduction}
\IEEEPARstart{D}{uring} its long existence, Chess has been the subject of much prior research, as it provides a contained environment for examining the multi-step thought process and pattern recognition. One of the most common topics of examination is what separates experts from novice chess players. Often credited as the first systematic investigation into chess expertise, the study presented by Adriaan D. de Groot in \cite{DeGroot1965} suggests that the key difference between expert and novice players is the ability to recall/reconstruct previous games rather than any cognitive superiority. This idea would be expanded upon by Eyal M. Reingold in \cite{Reingold2001,Reingold2005} using eye tracking as a means of peering into the minds of chess players. The result would be the development of chunk theory, which suggests that the main advantage of expert players is their ability to rapidly recognize patterns due to a larger long-term memory of the game. These patterns are in the form of “chunks” of different combinations of chess pieces. More recently, both resting and task state magnetic resonance imaging (MRI) and electroencephalogram (EEG) were used to investigate differences between players of varying skill levels. MRI-based methods showed little difference in the overall brain structure of players. Instead, expert players exhibited increased regional brain activation, notably in the fusiform face area (FFA) \cite{Bilalic201110206}. Likewise, recent EEG studies \cite{Rocha, VILLAFAINA2021113454} have demonstrated distinct activation patterns between expert and novice players at specific electrodes. Moreover, activations in the theta frequency band (4Hz to 8Hz) have been highlighted by \cite{VILLAFAINA2019140, Fuentes-Garcia2019ChessTheta, thepersionone} to increase in higher-skilled players. Nevertheless, there is no clear consensus regarding which electrodes and frequency bands are more strongly associated with chess performance. This absence stemming from the wide range of electrode positions cited as significant by various studies.

Leveraging these previously identified differences as features, prior studies have developed machine learning models to classify a participant’s chess skill level. These approaches have demonstrated strong classification performance using a combination of eye-tracking and body posture features, achieving accuracies up to 90.0\% \cite{Guntz2018Multimodal} and using MRI-only feature features achieving accuracies of 85.5\% \cite{Song2022ChessConnectivity}. On the other hand, although EEG-based features have proven to be effective in classification models for game-related tasks focusing on reaction speed \cite{He2024, MINAMI2024108351, Hafeez2021EEG}, there have yet to be comparable efforts for chess. Accordingly, the focus of our study is to address this gap in literature.

\subsection{Motivation}
EEG has already showcased its classification power in distinguishing experts and novices in other domains. This is driven by EEG's unique ability to provide a middle ground between the accessibility of eye tracking and the theoretical depth of MRI-based methods. In addition, recent advances have increased the portability of EEG \cite{s25165215,armand} and its integration in virtual reality (VR) setups \cite{LI2024100425, CHIOSSI2025103433}. Hence, we aim to apply EEG-based inference to chess, using it as a medium to investigate pattern recognition, recall, and multi-step decision making. Thereby, building up a human model which can be used for advances in human-computer interaction. For example, the development of automatic skill assessment based on brain activity during sample tasks, making use of VR simulations, allowing for easier creation, control and distribution. Recent studies have begun testing the feasibility of skill classification on occupational tasks, including air traffic control using eye tracking \cite{lanini2021} and computer-aided design (CAD) modelling using EEG \cite{Baig2019}. Moreover, portable EEG predictions can help anticipate errors in tasks, informing behaviour and decision-making in real-time. Steps toward this objective were taken by \cite{spuler2015, IWANE2023107524}, focusing on precise mouse/cursor-based movements. Overall, a greater understanding of deep thought patterns allows for the expansion of the above topics into more complex real-world applications.

The secondary aim of our research is to compare which of the previously identified EEG differences/features are the most significant. Therefore, by consolidating previous research, we hope to further relate EEG differences to established ideas such as chunk theory, providing a stronger foundation for future related work in chess. Moreover, this process can lead to a more generalizable framework, allowing consolidated EEG findings from chess research to be more readily applied to EEG investigations in other multi-step cognitive domains. This process will be compounded by the use of a low-channel device in data collection, further supporting integration with consumer-level hardware. 

\subsection{Research Scope}
Due to the wide scope presented by an entire chess game, a common abstraction used in literature is "$N$-Move Checkmate" puzzles, in which participants are asked to perform a checkmate of length $N$ moves from the given position. The use of puzzles allows for efficient data collection and provides a clear goal for participants, particularly important for beginners. Meanwhile, preserving the potential for deep thought and recognition analysis. Furthermore, by controlling the value of $N$ we can easily adjust the difficulty of the task, allowing for universal evaluation of all skill levels. Therefore, we aim to create a machine learning model which predicts puzzle outcome (defined as a binary 0/1 for the unsuccessful/successful solving of a puzzle) based on EEG signals recorded before the participant attempts their first move. Note, although the prediction of puzzle outcome is not directly the classification of categorical skill, the metrics would be highly correlated. Moreover, the use of puzzle outcome rather than hard skill classes such as "Novice" or "Expert" allows for greater interpolation, leaving room for intermediate players. This approach also relies less on skill bracket definitions, which are difficult to establish and distinguish in lower-end skill sets. Finally, by focusing on per-task prediction rather than classification, our results support a wider range of potential future applications.

Accordingly, we can define the following research questions:
\begin{itemize}
    \item \textbf{RQ1:} Can EEG signals anticipate success or failure in complex multi-step tasks, ahead of behavioural indicators?
\end{itemize}
This would be accomplished by the creation of a prediction model using interpretable feature extraction and evaluation across numerous feature sets. 
\begin{itemize}
    \item \textbf{RQ2:} Which EEG patterns represent the most important difference across participants of varying skill level?
\end{itemize}

The importance of individual features will be defined by the novel combination of a per-channel, per-frequency generalized linear mixed model (GLMM) significance analysis and a model post-hoc SHAP contribution analysis \cite{SHAP}. Afterwards, important individual feature would be compounded to form representative EEG patterns.
\begin{itemize}
    \item \textbf{RQ3:} Can EEG patterns be combined with established theories of chess expertise to construct a human model of multi-step puzzle solving?
\end{itemize}
Answering this research question would require linking significant EEG patterns to prior ideas of visual span and chunk theory using neuroscientific literature to form an applicable human model.

\section{Literature Review}
 \subsection{Investigations into Chess}
The question of what separates expert and novice chess players has a long history of academic investigation. One of the earliest and most influential studies was conducted by Adriaan D. de Groot \cite{DeGroot1965}. The study consisted of two experiments: 
\begin{itemize}
    \item Participants were asked to think aloud when searching for the best move in a given chess position.
    \item Participants were asked to reconstruct a chess position after viewing it for 5 seconds
\end{itemize}

The experiments found little difference in cognitive ability between experts and novices, with both groups exhibiting remarkably similar thought processes and search depth. The primary difference was the expert’s ability to easily reconstruct a chess position from memory. This finding later became the foundation for future theories on chess cognition. The study did contain one significant limitation. It relied on the player’s ability to accurately describe their thought process. Therefore, more rigorous method was needed to peer into the minds of chess players. Following Alfred L. Yarbus' work on eye movements \cite{Yarbus2010}, eye tracking emerged as a powerful tool for investigating cognitive processes.

Applying eye tracking analysis to chess, the studies conducted in \cite{Charness2001Perceptual, Sheridan2017Chess} concluded that chess experts tended to focus on more relevant areas of the board, in addition to requiring fewer fixations. Reingold et al. \cite{Reingold2001,Reingold2005} expanded these findings by analysing fixation patterns, gaze locations, and scan paths across players of varying skill. The conclusions from these studies led to the creation of chunk theory as an explanation for the difference between players. Chunk theory suggests that the main advantage of expert players is their ability to rapidly recognize patterns due to a larger long-term memory of the game. These patterns are in the form of “chunks” of different combinations of pieces of chess. Furthermore, expert players displayed a larger visual span, which is defined as the number of squares perceived per fixation. Allowing experts to process patterns on the board faster than novice players, who tend to fixate on individual pieces. Therefore, the combination of memorized chunks and larger visual span allows experts to make more accurate moves in shorter time frames. 


The demonstrated link between eye movement and the player's thought process was applied in machine learning models. Guntz et al. \cite{Guntz2018Multimodal} used eye-tracking features alongside emotion and body posture for chess skill classification. The proposed Support Vector Machine (SVM) model achieved up to 90\% accuracy with all feature sets. However, when relying solely on eye-tracking features, accuracy dropped to 62.0\%. This was later improved by \cite{SUKHORUKOV2026100998}, who developed chess-specific eye-tracking features based on chunk theory, achieving 89.1\% accuracy for chess puzzle outcome classification. Highlighting the substantial improvement achievable through the incorporation of deeper theory-based features.

Although eye tracking features have shown their effectiveness, brain-related features stemming from structural and activation differences could offer greater insight into the root cause of what separates expert and novice players. Acting as a cause and combination of former surface level features such as emotion, body posture and eye movements. Furthermore, brain activity offers an opportunity to evaluate whether established theories, such as chunk theory and visual span, are reflected in activation patterns within regions associated with long-term memory, pattern recognition, and visual processing.

\subsection{Structural and activation differences of the brain}
\subsubsection{MRI-based Difference}
To investigate the neural basis of chess expertise, researchers began using neuroimaging techniques, particularly magnetic resonance imaging (MRI). The authors of \cite{HANGGI2014152} explored the brain structural difference between expert chess players and a control group. Resting-state MRI combined with voxel-based morphometry identified only two main structural differences. Firstly, chess players have reduced gray matter volume and cortical thickness in the occipito temporal junction (OBJ). Secondly, chess players demonstrated increased mean diffusivity within two clusters of the left superior longitudinal fasciculus (LSF). These findings are consistent with \cite{Duan2012}, who also reported reduced caudate nucleus volume in expert players. 
However, these structural variations are highly dependent on other factors such as age and general cognitive engagement/use. 
Moreover, it is uncertain if these differences come as a cause of better performance or a consequence of extensive experience with the game. The latter interpretation is consistent with chunk theory, which attributes expertise to recall from accumulated long-term knowledge. Therefore, a greater and more concrete contrast between chess players could be displayed in brain activations rather than structural differences.

Combining task-state eye tracking and MRI brain activation data, Merim Bilalić et al conducted a study involving participants determining whether four bishops are present in a given chess position \cite{Bilalic2010}. The chess positions were either randomly generated or taken from real games. The results showed that expert player's advantage was limited to real chess positions. MRI data showed that chess-specific object recognition was accompanied by bilateral activation of the OBJ, whereas chess-specific pattern recognition was related to bilateral activations in the middle part of the collateral sulci. A year later, Merim Bilalić et al would examine the role of the fusiform face area (FFA) in chess recognition \cite{Bilalic201110206}. The study found that FFA had higher activations in expert players in both random and real chess positions, suggesting that FFA is not only responsible for face recognition but has a more general familiar structure recognition property. 

Limei Song et al utilized resting-state fMRI to perform hub analysis (examination of highly connected brain regions) on chess players with varying skill levels \cite{Song2020PosteriorFusiform}. The findings confirmed a higher functional connectivity strength in the right posterior fusiform gyrus. Moreover, there was increased connectivity between the right posterior fusiform gyrus and both visuospatial attention and sensorimotor networks in expert chess players. 
In later work, Limei Song et al \cite{Song2022ChessConnectivity} presented research suggesting that chess experts demonstrate significantly increased functional connectivity in the anterior middle temporal gyrus (aMTG) and primary visual cortex (V1), which offers an explanation for the larger visual span of expert players. Using these distinctions, the researchers were able to build a SVM-based classifier between expert and novice players, achieving an accuracy of 85.5\%.

\subsubsection{EEG-based Difference}
Besides MRI-related methods, electroencephalogram (EEG) also showcased its capability in investigating chess player differences. Researchers in \cite{Rocha} conducted a study comparing task-state EEG signals between a beginner and an experienced group of players answering yes/no questions about a given chess position. Each position had a total of 5 questions related to: (i) Object recognition, (ii) Check, (iii) Checkmate, (iv) Checkmate in one move and (v) Piece movement. Afterwards, they employed a low-resolution brain electromagnetic tomography (Loreta) on EEG data to localize neuronal generators in a 3D map, allowing for accurate visualizations of brain activity. Note, only EEG data from the last two seconds before the participant's answer was used. The largest differences were observed in two main areas: 
\begin{enumerate}
    \item Beginners showed high activity in F7, T7, P7, O1, O2, and T6, whereas experienced player's activity was largely restricted to P7, O2 and Oz.
    \item Experienced players showed greater relative activity in the left hemisphere (F3 and F7), while beginners showed greater right hemisphere activity (F4 and F8).
\end{enumerate}
Electrode positions are reported according to the updated 10-20 system \cite{1020system}.

Santos Villafaina et al compared rapid (15-minute game) and lightning chess (1-minute game), finding increased posterior theta power (4--8 Hz) under time pressure \cite{VILLAFAINA2019140}. This suggests that quick recognition of chess pieces as described by chunk theory, and prompted by the time pressure, is linked to posterior theta activity. Moreover, frontal regions were shown to have increased activations when more time was given to make a decision. The significance of theta power was also noticed in \cite{Fuentes-Garcia2019ChessTheta} when investigating EEG signals of chess players with increasing opponent difficulty. The findings suggested that although the losing group had a higher average theta power, the winning group portrayed a greater increase in theta power as difficulty increased. The greatest regional differences between the winning and losing groups were present in C3, P7, P8, P4 and Pz. Similar conclusions were also made by \cite{thepersionone}, who examined the effects of a 12-week-long chess training session on participants' EEG brain activations. Participants were split into a normal chess training and time-limited chess training groups. The results highlighted that chess training increased the absolute and relative power index of theta and alpha waves in F3, Fz, F4, C3, Cz and C4 regions. Moreover, these differences were more pronounced in the time-limited group. Collectively, these studies emphasize the link between theta power and chess performance, specifically in difficult or time-pressured environments. Santos Villafaina et al's more recent work of reviewed the difference between expert and novice players in endgame chess positions using a combination of task-state EEG and heart rate variability (HRV) \cite{VILLAFAINA2021113454}. The results found no difference between expert and novice players in beta or theta bands, which could be due to the lack of time pressure and the limited number of endgame puzzles tested (all of which had basic checkmate patterns). Instead, the study suggested that expert players exhibit more alpha EEG power spectrum in the occipital area (O1 and O2 electrodes) during endgames.

Taken together, structural and activation differences of the brain have demonstrated greater insight into the separation of expert and novice players, alongside the effects of time pressure. Moreover, the aforementioned results provide some support for previous concepts of chunking theory and visual span.

Overall, EEG bridges the gap between the accessible, affordable, and portable nature of eye tracking and the high precision of MRI-based approaches. However, unlike both MRI and eye-tracking, there have yet to be any attempts to build prediction models based on EEG features for chess. Furthermore, by sampling from the previously identified regional differences, a contribution analysis on the model can determine which features are most important. Nevertheless, EEG-based inference has been successfully demonstrated in other domains.

\subsection{EEG-based Inference} 
\subsubsection{Non-gameplay Related Inference}
Parallel to the developments in chess, EEG has been used in the creation of machine learning models for a wide variety of applications. One direction was the prediction of epileptic seizures. Researcher in \cite{s20123346} used EEG data captured 10 minutes before a seizure, alongside heart and muscle-related sensors such as electrocardiogram (ECG), photoplethysmograph (PPG) and electromyography (EMG). The authors were able to produce a neural network demonstrating an impressive 0.85 $R^2$ value for epileptic seizure prediction. The method was expanded upon by \cite{a18080492} with the introduction of Fourier neural networks. Consequently, achieving an accuracy of 99.0\% with a zero false positive rate, at the cost of slower computation time in resource-constrained environments. Moreover, the classification of depression using EEG data was proposed in \cite{CHANGIZI2025107921}. The researchers achieved a 96.2\% accuracy using a K-nearest neighbour model (KNN), which leveraged the Welch signal processing technique for feature extraction consisting of a Reductionism and Relativism segments \cite{welch}. 




Another direction for EEG-based inference was expert/novice classification in professional tasks such as 3D modelling using computer-aided design (CAD) systems. The authors of \cite{Baig2019} presented a novel approach to representing the information flow between electrodes. 
The approach calculated normalized transfer entropy, measuring how much information signal $y$ provides about the future of signal $x_{n+1}$ beyond the information in $x_n$.
From these signal relations, a graph network was created presenting the flow of information, which was used as features for a KNN model, reaching an accuracy of 90.0\%. 

\subsubsection{Gameplay Related Inference}
More recently, EEG inference was applied to games. The authors of \cite{He2024} investigated EEG-based classification for "rock, paper, scissors". Independent component analysis (ICA) was applied to the EEG data to identify and correct blinking and motion artifacts. Afterwards, the data was split into 5 frequency bands of 1–4Hz, 4–8Hz, 8–12Hz, 12–16Hz, and 16–20Hz. For feature extraction, common spatial pattern (CSP) was used due to its potential to distinguish different spatial patterns for different decision‐making responses and improve signal‐to‐noise ratio as demonstrated by \cite{4408441}. 
The best accuracy reached was 46.0\% using a decision tree model (DT). On the other hand, a multilayer perceptron (MLP) had the highest number of participants for which statistically significant classifications can be made (31 out of 35). 

An alternative feature extraction algorithm was presented in \cite{NEURIPS2024_4540d267} called "EEG Pretrained Transformer (EEGPT)". EEGPT is a 10 million parameter pretrained
transformer model aimed at achieving universal EEG feature extraction using a dual self-supervised learning method with local spatio-temporal embedding. These embeddings linearly combine two components: (i) equally sized patches representing a time segment for a specific channel and (ii) channel embeddings. Training involves reconstructing masked patches using the embeddings. EEGPT managed to showcase impressive results across multiple datasets, beating out previous approaches such as BENDR \cite{kostas2021bendrusingtransformerscontrastive}. Combined with its pre-trained nature, it is very suitable for EEG chess applications, which often have insufficient sized dataset for training neural networks from scratch. However, due to the use of a neural network, the interpretability of individual features is lost when compared to more classical approaches. Therefore, to sufficiently answer the second research question, we limit our investigation to manual interpretable feature extraction methods. Allowing for the use of generalized linear mixed model (GLMM) and SHAP contribution analysis \cite{SHAP} for inference based on individual channels and frequencies.

Match outcomes predictions were presented in \cite{MINAMI2024108351} for a competitive esports game "Street Fighter". The goal of "Street Fighter" is to battle against your opponent's character using different combinations of inputs and timings. The study compares performance between traditional data metrics such as online ranking and EEG data. From the tested models, Light Gradient-Boosting Machine (LightGBM) \cite{lightGBM} based on DT performed the best, reaching an accuracy of 80.4\% when only using EEG data. This was reduced to 62.5\% accuracy when using only traditional features. The combined performance only offered a small increase to a total of 80.8\% accuracy. Hence, these results demonstrate the predictive power of EEG features over traditional methods. The most important channels were found to be located in the parietal brain areas; C4, C2, C1, P8 and C3, in particular the beta frequency (13–30 Hz). 

In terms of expert and novice classification, \cite{Hafeez2021EEG} presents up to 98.0\% accuracy using a KNN model in a mobile game called "Temple Run". The objective of the game is to react as quickly as possible to oncoming obstacles to dodge them. The authors utilized the 'EEG Emotiv Epoc system' to aid the removal of artifacts linked to muscle movements. The system uses the distribution of additional sensors around the face to triangulate muscle sources and classify which EEG signals come as a result of those sources. To select the most important channels, a correlation-based feature selection was performed on the averaged power of each channel over time, showing AF3 and P7 to be the most significant. Afterwards, the Welch method was applied for feature extraction from the selected channels. Similar results were also achieved by \cite{Anwar2016} for "Temple run" using a Naive Bayes model. However, success in "Temple Run" and "Street Fighter" relies heavily on reaction speed and precise muscle movements/timing. These elements are not present in chess, which relies more on multi-step depth analysis and memory recall. Therefore, the dominant EEG channels in our study will likely greatly differ from those above. Furthermore, this difference underpins the novelty of chess predictions.

Finally, researchers in \cite{Russell2025} explored the use of a low-channel EEG device in a chess environment alongside other established cognitive paradigms (N-Back, Stroop, and Mental Rotation). The chess environment consisted of 6 rounds of 30 puzzles, with varying difficulty, taken from "Lichess.com". A total of 17 participants, with 'Elo' rating varying from 1400 to 2200 (representing intermediate to expert level players), were examined. The study presents an extensive method for pre-processing data aimed at low channel devices (four channel device, using only AF7 and AF8). The method involves collecting rest data before the start of the trial for each participant. Afterwards, an Autoreject algorithm, proposed in \cite{JAS2017417}, is applied to the rest data. The algorithm is able to identify and repair movement-related artifacts in the EEG data, such as blinks and head tilts by interpolating from adjacent channels or removing segments entirely. The clean rest data is used to train an Artifact Subspace Reconstruction (ASR) model \cite{ASR}, which was then applied to the trial data. The ASR model is able to enhance and restore the artifact-containing segments in trial data while also preserving valuable brain signals. This method ensures quality data extraction for feature creation, even with limited channels. Using the data, the authors aimed to investigate cognitive load differences in different environments. For chess, ANOVA test was used to conclude a significant difference in workloads. However, using a Random Forest classifier (RF), the authors managed to only achieve a 53.5\% F1 score for chess workload classification. This may be due to a combination of factors;
\begin{enumerate}
    \item The channels used were not explicitly related to chess performance.
    \item Only intermediate to expert chess players were present in the study.
    \item Only Random forest classifier was considered.
    \item The participants were under time pressure during the chess puzzle, potentially affecting their cognitive state.
\end{enumerate}
Furthermore, although cognitive load could represent a singular factor in predicting chess puzzle outcome, it is far from the only factor, as shown by prior literature. Additionally, the study does not evaluate the time domain of the EEG signal, which has proven to be a significant distinction between skill levels. Nevertheless, the study represents a solid foundation which our study aims to expand on. 

\subsection{Closing Statement}
In conclusion, many studies apply and highlight brain activation differences between expert and novice chess players using both MRI and EEG methods. In parallel, EEG-based features have shown significant results in machine learning inference. However, despite these advances, our literature review demonstrates a gap in applying EEG-based prediction models for chess puzzle outcome, as summaries in Table \ref{tab:ml_summary}. Therefore, answering our research questions should present substantial novelty to the topic. Specifically, we aim to demonstrate the feasibility of outcome prediction in complex multi-step environments through the creation of richer, theory-driven EEG features. Furthermore, by consolidating previously identified EEG channel and frequency-band differences, evaluating their relative importance using the novel combination of GLMM and SHAP contribution analysis, we aim to connect these findings to established chess theory and lay the foundation for a human model of multi-step cognition.

\begin{table*}[!t]
\centering
\caption{Summary of the most relevant machine learning results found in the literature review}
\label{tab:ml_summary}
\renewcommand{\arraystretch}{1.2}
\rowcolors{2}{gray!15}{white}
\begin{tabular}{p{1cm} p{1.5cm} p{2.5cm} p{2.8cm} p{4cm} p{1cm}}
\toprule
\textbf{Accuracy} & \textbf{Classifier} & \textbf{Data Type} & \textbf{Task} & \textbf{Outcome} & \textbf{Ref.} \\
\midrule
 90.0\%&  SVM& Eye Tracking, Emotion, Body posture & Chess & Skill Level Classification & \cite{Guntz2018Multimodal} \\
 89.1\% & RF & Eye Tracking & Chess & Puzzle Outcome Classification & \cite{SUKHORUKOV2026100998} \\
 85.5\%&  SVM& MRI & Chess & Skill Level Classification & \cite{Song2022ChessConnectivity} \\
 90.0\%&  KNN& EEG & CAD Software & Skill Level Classification & \cite{Baig2019} \\
 46.0\%&  DT& EEG & Rock-paper-scissors & Next Move Prediction & \cite{He2024} \\
 80.4\%&  LightGBM& EEG & "Street Fighter" & Match Outcome Prediction &  \cite{MINAMI2024108351}\\
 98.0\%&  KNN& EEG & "Temple Run" & Skill Level Classification &  \cite{Hafeez2021EEG}\\
 53.5\%&  RF& EEG & Chess & WorkLoad Classification & \cite{Russell2025} \\
\bottomrule
\end{tabular}
\end{table*}

\section{Methods}
 \subsection{Data Collection}
\subsubsection{Participants}
\begin{figure}[!t]
    \centering
    \includegraphics[width=0.7\linewidth]{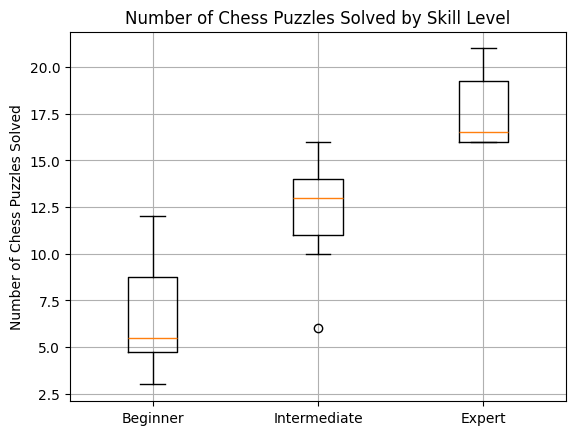}
    \caption{Box-plots showing the number of correctly solved puzzles for each skill category.}
    \label{fig:boxplot}
\end{figure}

A total of 21 participants (19 male, 2 female) with an average age of $20.3 \pm 1.2$ were recruited. The observed gender distribution is consistent with the substantial male bias reported in the global chess population \cite{smerdon2026geci}. Therefore, not the result of deliberate recruitment bias. Following a within-participant design, each participant was asked to solve the same 23 hand-picked Chess puzzles. The participants' skill level was grouped into 3 categories. Note, the study focuses on puzzle outcome predictions rather than participants' skill category classification. Therefore, the three categories were never used in model training. Rather, they were only used for recruitment purposes (ensuring a fair distribution of skill in the data) and additional post-hoc accuracy analysis. 
\begin{itemize}
    \item \textbf{Expert} - An elo rating of 1900 or above. Total of 6 participants.
    \item \textbf{Intermediate} - An elo rating of 1000 to 1900 and plays chess consistently.  Total of 7 participants.
    \item \textbf{Beginner} - An elo rating of less than 1000 or only a basic understanding of the game.  Total of 8 participants.
\end{itemize}
The inclusion criteria for the study were: (i) basic understanding of the rules of chess, (ii) comfortable wearing EEG equipment, (iii) no prior diagnosis of any neurological disorders. Figure \ref{fig:boxplot} shows the number of puzzles solved for each skill category. The Spearman correlation between categorical skill and number of puzzles solved was $0.87$, with a p-value $\approx 0.000$.
\subsubsection{Experiment Setup}
\begin{figure}[!t]
     \centering
     \includegraphics[width=0.85\linewidth]{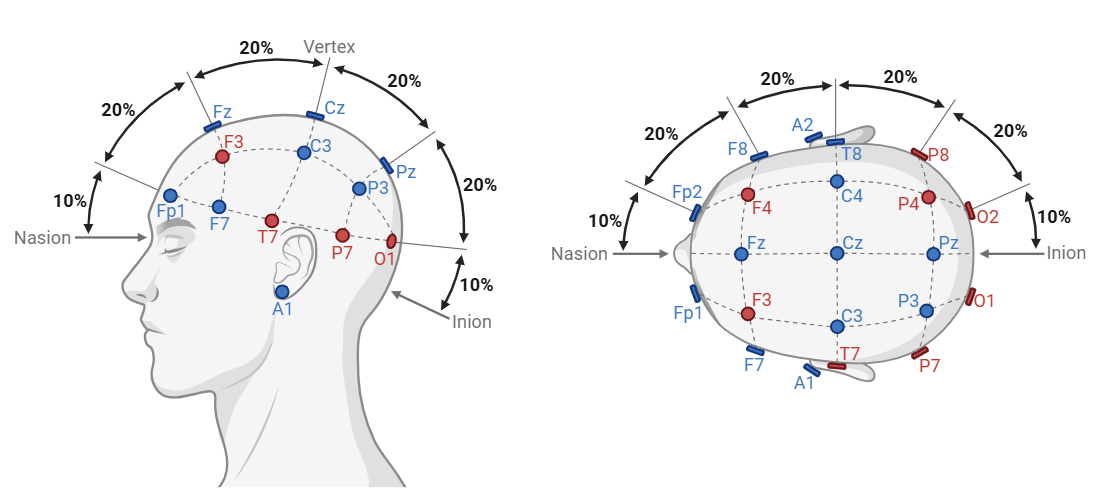}
     \caption{Diagram showing the selected 8 channels (red) from the 10-20 electrode placement system (blue). Original template was created with BioRender.com}
     \label{fig:1020_system}
 \end{figure}

The EEG data was collected using a portable 8-channel EEG device "Starstim 8" from Neuroelectrics, sampling at 500Hz. The accompanying software, called "NIC 2", was used to set up the device and record the data. The positions of the 8 channels were placed in accordance with the 10-20 system \cite{1020system}. The channels were chosen based on highlighted channels in previous literature representing the greatest difference between novice and expert chess players. Table \ref{tab:eeg_channels} provides a detailed breakdown of the chosen channels; F3, F4, T7, P4, P7, P8, O1 and O2. The resulting channel layout is visualized in Figure \ref{fig:1020_system}. Note, locations of EEG electrodes are labelled as "Approximate Areas" due to inherent variation in cap fitting per participant and no direct mapping of the 10-20 system to precise brain structure.  In addition, "Starstim 8" uses two reference channels labelled CMS and DRL, which are placed on either side of a participant's ear using an ear clip, for signal quality calculations. 
\begin{table*}[!t]
\centering
\caption{Description of the EEG channels used and their accompanying literature}
\label{tab:eeg_channels}
\renewcommand{\arraystretch}{1.2}
\rowcolors{2}{gray!15}{white}
\begin{tabular}{p{2.5cm} p{6.5cm} p{5cm}}
\toprule
\textbf{Channel} & \textbf{Approximate Area} & \textbf{Previous Literature} \\
\midrule
F3 & Left frontal region – dorsolateral prefrontal cortex (DLPFC) 
& \cite{Rocha, VILLAFAINA2019140, thepersionone} \\

F4 & Right frontal region – dorsolateral prefrontal cortex (DLPFC) 
& \cite{Rocha, VILLAFAINA2019140, thepersionone} \\

T7 & Left temporal region – middle temporal cortex 
& \cite{Song2022ChessConnectivity, Rocha} \\

P4 & Right parietal region – inferior parietal cortex 
& \cite{Fuentes-Garcia2019ChessTheta} \\

P7 & Left temporoparietal region 
& \cite{Rocha, Fuentes-Garcia2019ChessTheta} \\

P8 & Right temporoparietal region 
& \cite{Fuentes-Garcia2019ChessTheta} \\

O1 & Left occipital region – visual cortex 
& \cite{Song2022ChessConnectivity, Rocha, VILLAFAINA2021113454} \\

O2 & Right occipital region – visual cortex 
& \cite{Song2022ChessConnectivity, Rocha, VILLAFAINA2021113454} \\
\bottomrule
\end{tabular}
\end{table*}
\subsubsection{Experiment Procedure}
Before the trial began, participants were given a verbal briefing to outline the steps of the experiment. Additionally, a participant information sheet was given alongside a participant consent form.  After the participant read through both documents, they were given time to ask questions about the study. If they were happy to proceed with the study, the consent form would be signed and the trial would begin.

Firstly, the participant was asked to sit in front of a computer screen. An EEG cap was then aligned and fitted on the participant's head. If the cap did not fit or made the participant uncomfortable, the participant was excluded from the study. The cap was then temporarily taken off and equipped with the electrode holders. Conductive gel was placed at each of the 8 electrode positions and a cotton-tipped swab was used to gently part the hair. Conductive gel was then removed and reapplied to avoid contamination and air pockets. Afterwards, the electrode caps were placed onto the holders and the corresponding electrodes were locked onto the caps. Finally, the two reference electrodes were attached to the gelled ear clip and placed firmly on the participant's ear. Following the EEG device setup, "NIC 2" software was used to check the signal quality of each electrode using the in-built quality index calculation \cite{neuroelectrics_2022}. If any electrodes showed a red quality index (0.8 - 1.0), the setup process was redone.  The average quality index across all electrodes was $0.51 \pm 0.22$ at the start of the trial and $0.50 \pm 0.22$ at the end of the trial.

\begin{figure*}[!t]
    \centering
    \includegraphics[width=1\linewidth]{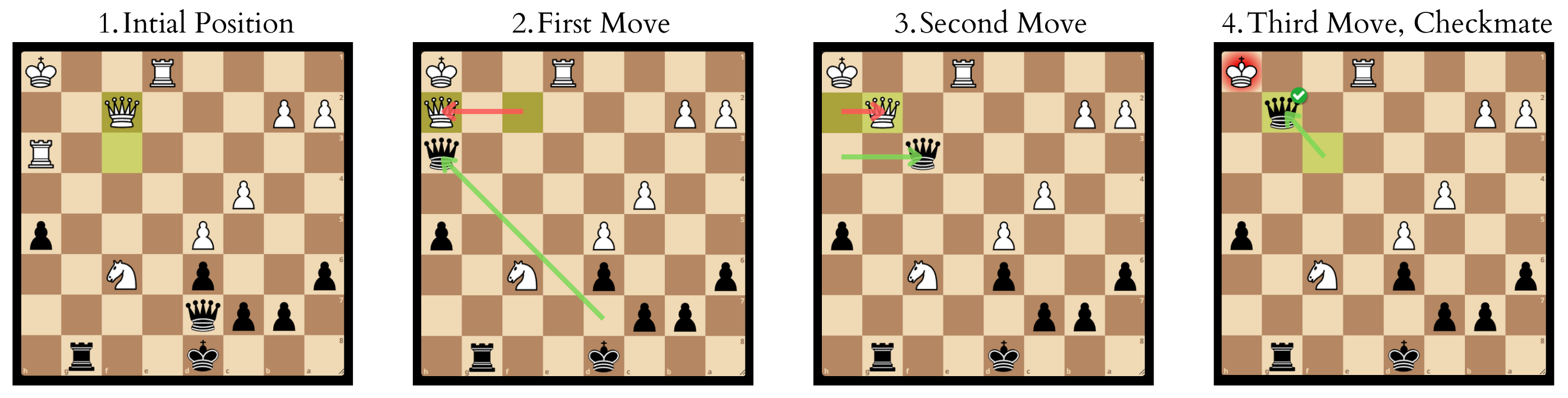}
    \caption{The correct checkmate sequence for Puzzle 13. Green arrows represent participants' moves (playing as black).  Red arrows represent resulting computer moves.}
    \label{fig:chess-puzzle}
\end{figure*}

Secondly, a rest EEG signal was recorded by having the participants relax for a total of 3 minutes (1.5 minutes eyes open, 1.5 minutes eyes closed). Thirdly, the participants were shown a total of 23 "$N$-Move Checkmate" chess puzzles obtained from a popular online chess platform \hyperlink{lichess.org}{Lichess.org}. The puzzles required the participant to find the checkmate in a given position, with the length of the checkmate sequence ($N$) varying from 1 to 5 moves. An example of such a sequence can be seen in Figure \ref{fig:chess-puzzle}. The puzzles were hand-picked to cover a wide range of strategies. These included: discovered check, sacrificing, underpromotion, forking, skewer, clearance and attraction. A detailed breakdown of the puzzles used is seen in Table \ref{chess_puzzle_table} in the Appendix. The first puzzle was used as an example for the participants to get used to recognizing and moving the pieces. Furthermore, the last puzzle was removed from the data pool due to no participants being able to solve it. Likely due to it requiring a two move checkmate consisting of a queen sacrifice followed by a knight underpromotion. Most high-level participants went for a safer 3 or 4 move checkmate strategy which was classified as incorrect. Therefore, leaving a total of 21 puzzles suitable for data analysis. Note, the participants were informed that all puzzles would end in a checkmate, but were not told how many moves a specific puzzle requires. A puzzle is only considered to be solved correctly if a participant finds the shortest checkmate sequence possible. A soft 1.5-minute time limit was given per puzzle (a text prompt notified participants when time elapsed and encouraged them to make their best move). After solving a puzzle, participant were not told if their answer was correct or not. The timing of rest EEG signals recordings, displaying puzzles and recording participant move accuracy (0 for unsuccessful attempt, 1 for successful attempt) was done by an automated Python script.

Mock trials containing a subset of participants; two beginners, two intermediates and two expert players (5 male, 1 female) with an average age of $20.8 \pm1.1$ were conducted. The mock trials used 21 different "One-move checkmate" puzzles with no time limit. This initial approach was changed due to the "One-Move Checkmate" puzzles being too easy for intermediate and expert chess players. Furthermore, the "One-move checkmate" puzzles combined with infinite time can be reduced to a simple mental trial-and-error exercise. As a result, even novice level players managed upwards of 75\% success rate. Leading to the dataset to contain a success/failure balance of 0.83. Therefore, to prevent an extreme bias towards 1 (success), a time limit and "$N$-Move Checkmate" puzzles were introduced. 

Finally, after the trials had ended, the participants were thanked for their participation and given a debriefing sheet along with time to ask any further questions. 

The above experiment was reviewed by the Biomedical Science Research Ethics Committee at the University of Bath and was given a favourable opinion. The corresponding ethics reference number is 13127-15470.
\subsection{Data Pre-processing}
\begin{figure}[!t]
    \centering
    \includegraphics[width=1\linewidth, trim=250 0 0 0, clip]{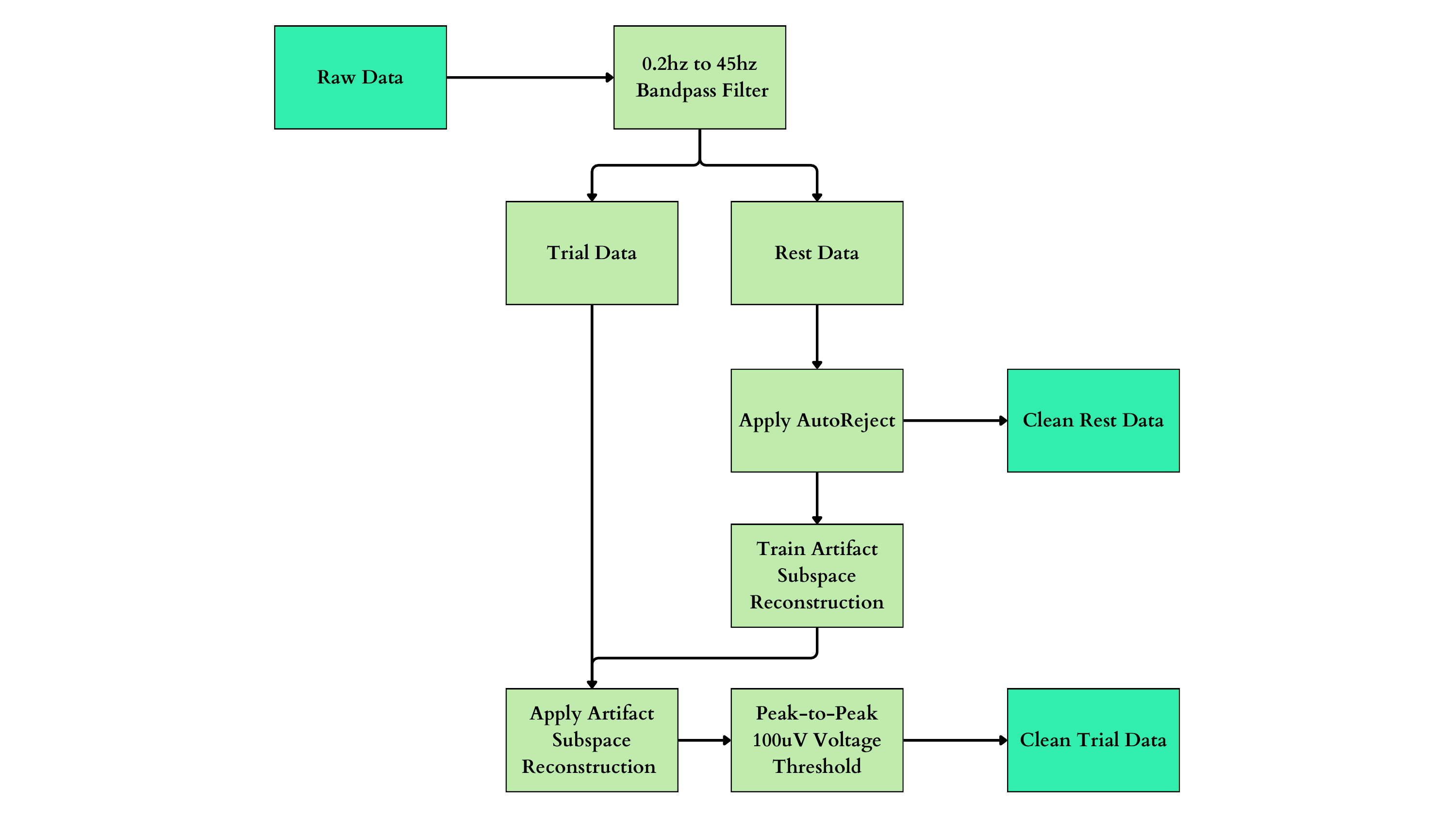}
    \caption{Flowchart visualising the automated data cleaning process.}
    \label{fig:data_cleaning_diagram}
\end{figure}
The data pre-processing pipeline used is an iteration upon the one seen in \cite{Russell2025}, which demonstrated positive results in low-channel EEG devices. Firstly, the data collected from the EEG device included a Top-Notch filter of 50Hz. In addition, a 0.2Hz to 45Hz Bandpass filter was applied using overlap-add FIR filtering. The order of the FIR filter, calculated as $Length - 1$, was set at 8250. Note, 0.2Hz was chosen as the lower bound because a 0.1Hz cutoff produced artifacts during the application of subsequent automated cleaning algorithms, which typically use a 1Hz high-pass filter. A 1Hz lower bound was avoided to prevent potential distortion of the delta frequency band (1-4Hz).

Secondly, the data was split into rest and trial data (which contained 21 individual puzzle trials, reduced from 23 as previously mentioned). The partitioning was performed based on the timesteps recorded by the automated Python script. Note, the end of a puzzle is defined as the moment the first move is attempted. 

\begin{figure}[H]
    \centering
    \includegraphics[width=1\linewidth, trim=0 0 0 35, clip]{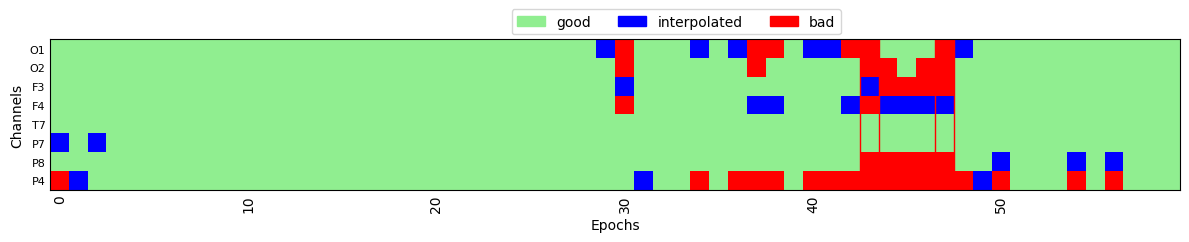}
    \caption{Example of a rejection log produced by Autoreject for participant 1's rest data. Green represents good/kept epochs. Blue represents interpolated/kept epochs. Red represents bad/dropped epochs. }
        \label{fig:autoreject}
\end{figure}

Afterwards, the AutoReject algorithm \cite{JAS2017417} is applied to the rest data epoched at 3 seconds. The AutoReject algorithm aims to identify bad epochs, which are then either dropped or interpolated. The identification of bad epochs is done by the combination of cross-validation and an evaluation metric to estimate the optimal peak-to-peak threshold. The threshold is estimated on a per-channel basis. If a bad epoch only contains a few bad channels, interpolation is used to repair the epoch based on the remaining clean channels. The purpose of applying Autoreject was to produce a clean sample of rest data which is representative of the trial data. Therefore, the max number of interpolated channels per epoch was decreased to 2, to avoid significantly changing the signal structure and factoring in the limited number of channels available. The rest of the parameters were kept as default (set by the official implementation presented in the paper). 
Figure \ref{fig:autoreject} shows an example of a rejection log produced by Autoreject for participants' rest data.

\begin{figure}[H]
        \centering
        \includegraphics[width=1\linewidth, trim=340 200 300 200, clip]{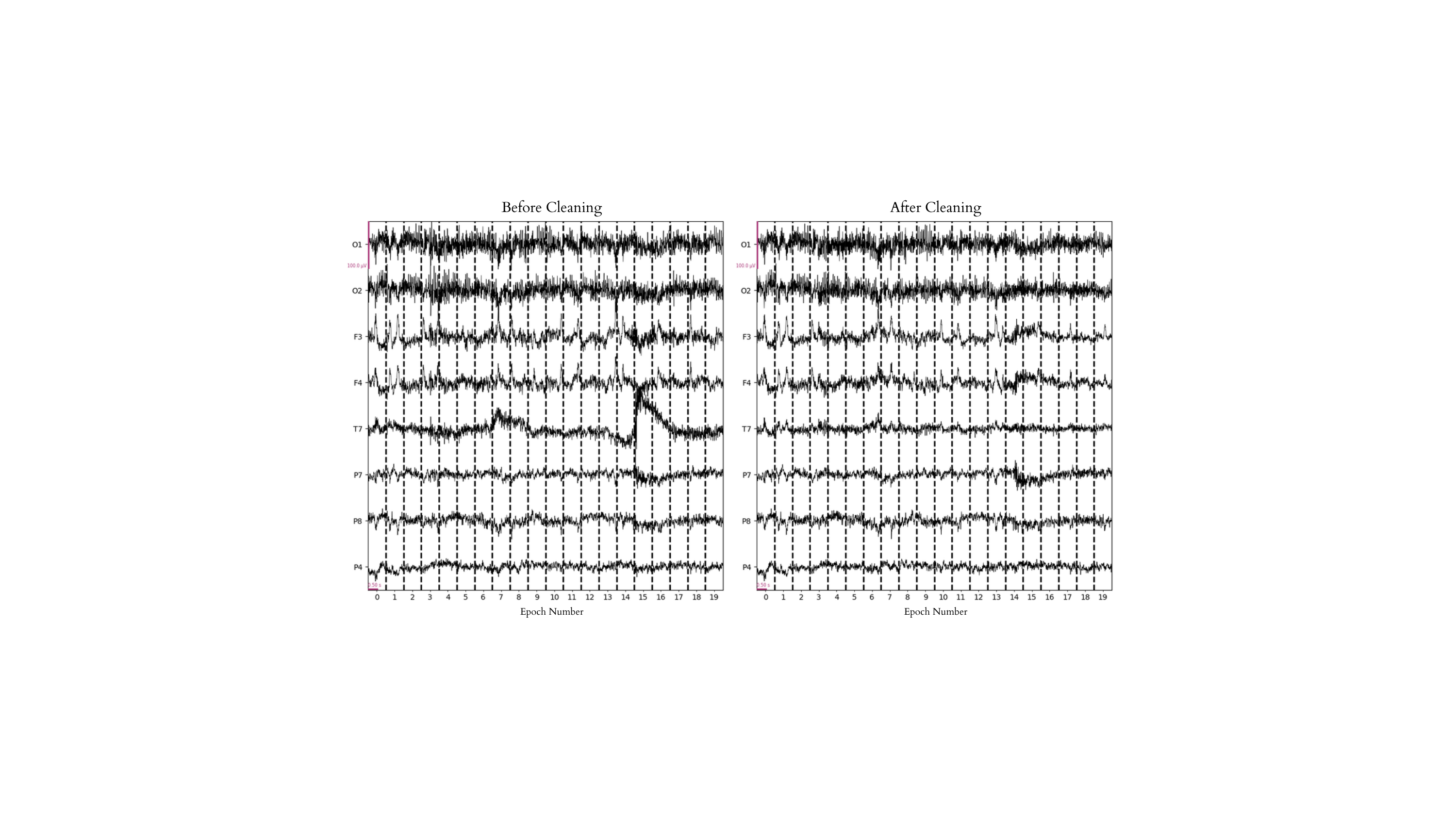}
        \caption{A section of EEG data taken from participant 3, puzzle 3, before and after data cleaning.}
        \label{fig:dataclean}
    \end{figure}

The cleaned rest data is then fed to the Artifact Subspace Reconstruction (ASR) model \cite{ASR} as training data and then applied to the trial data. ASR uses a sliding-window Principal Component Analysis to identify EEG time points which contain high-variance signal components exceeding a threshold relative to the covariance of the training dataset. Each identified time point is then linearly reconstructed from the retained signal subspace based on the correlation structure observed in the training data. Typically, the threshold value is constant for all participants. However, to preserve as much usable data as possible, we introduce adaptive aggressiveness, which scales the threshold between a standard deviation cutoff of 3.5 and 6 based on the quality index given by the "NIC 2" software for a participant. The lower and upper bounds of 3.5 and 6 were determined based on manual visual inspection of a subset of trials and the recommended values in the official documentation \cite{ASR_extra}. Finally, a Peak-to-Peak 100$\mu$v Voltage threshold rejection is applied to the trial data epoched at 0.5 seconds. 
Figure \ref{fig:dataclean} shows a before and after data cleaning comparison of a section of EEG data taken from participant 3, puzzle 3. In this case, the artifact being removed has been caused by a loose T7 electrode (electrode pop artifact).
The data loss for a trial is calculated as the percentage of post-cleaning 0.5 second epochs sufficiently different from their pre-cleaning counterparts. Determined by a Pearson correlation, where any epoch with a correlation coefficient of less than 0.7 is classified as sufficiently different. This method of calculating data loss is taken from \cite{Hazarika2024}, which evaluates ASR and other automatic data cleaning methods. The average data loss across all trials was 12.01\% with a standard deviation of $\pm$24.74\%. Due to the focus of the study being per-puzzle rather than per-participant, trials were rejected individually rather than grouped together for a participant. Therefore, a trial would be rejected if it exceeded 40\% data loss. The final amount of data points (trials) kept was 383/441 (87\%). Note, this value includes the loss of 8 trials for participant 21 due to a Lichess.com server host malfunction. The success/failure balance of the resulting data set was 0.53 - a significant improvement when compared to the puzzles used in the mock trials. For clarification, a perfect success/failure dataset (equal number of solved and unsolved puzzles) would have a balance of 0.50.
Figure \ref{fig:data_cleaning_diagram} shows a flowchart summarizing the entire data cleaning process. The data pre-processing pipeline was implemented in Python using the following packages: \texttt{Numpy}, \texttt{Pandas}, \texttt{MNE}, \texttt{autoreject} and \texttt{meegkit.asr}.

\subsection{Feature Extraction}
\begin{figure}[!t]
    \centering
    \includegraphics[width=1\linewidth, trim=70 0 0 0, clip]{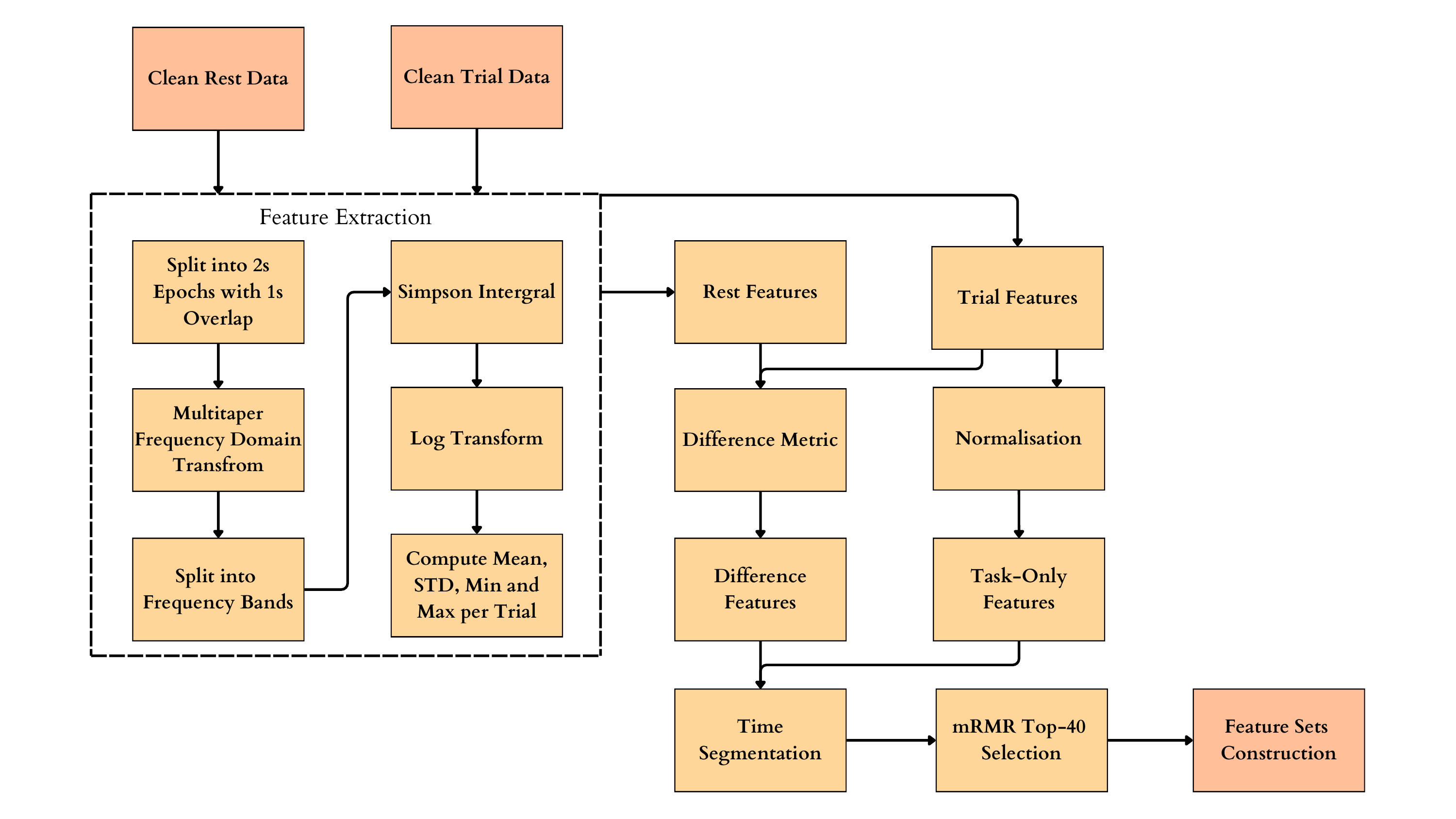}
    \caption{Flowchart visualising the feature extraction and selection process.}
    \label{fig:FE-diagram}
\end{figure}

The feature extraction pipeline used aims to extend the general approach seen in \cite{Russell2025} using chess-specific theory. Given an EEG sample, it is split into 2 second epochs with a 1 second overlap. Each epoch was transformed into the frequency domain using Multitaper power spectral density (PSD) estimation \cite{multitaper, multitaperold}. The bandwidth was set to $\pm1$Hz using adaptive weights to combine the tapered spectra into PSD. The PSD was normalized by sampling rate and signal length. The data was then split into the following frequency bands; $\delta$: 1 - 4, $\theta$: 4 - 8, $\alpha_0$: 8 - 12, $\alpha_1$: 12 - 16, $\beta_0$: 16 - 25, $\beta_1$: 25 - 30, $\gamma_0$: 30 - 36, $\gamma_1$: 36 - 45. The bands were decided as a middle ground between the ones used in \cite{Russell2025} and \cite{He2024}, the latter showed strong prediction performance but did not include higher frequency bands. The use of overlapping 2 second epochs provided additional data for the Multitaper transform, enabled a low bandwidth while minimizing smoothing and keeping the 1 second fine-grain resolution of epochs. Therefore, increase the accuracy of our frequency band and future time segmentation analysis. Note, Welch power spectral density estimation \cite{welch} was tested as an alternative, but consistently underperformed when compared to Multitaper. To find the overall power in a given frequency band, Simpson integral was applied, followed by a Log transform. Finally, the mean, standard deviation (std), max and min are calculated across all epochs of the EEG sample. This produced a total of 256 features (8 channels $\times$ 8 frequency bands $\times$ 4 metric). 

Using the feature extraction pipeline mentioned above, two types of features were designed:
\begin{itemize}
    \item \textbf{Task-only Features} - The feature extraction pipeline is applied to the trial data. Per-participant z-score normalization is then performed. Resulting features represent the relative variation in a participant's brain activity during a chess trial.
    \item \textbf{Difference Features} - The feature extraction pipeline is applied to the trial and rest data. The difference between trial features and the corresponding rest feature is calculated using; RMSE for a magnitude-only (unsigned) measure and a subtraction for a magnitude and direction (signed) measure. The resulting features represent the change in a participant's brain activity from rest to trial. Difference features aim to more closely capture the theoretical difference between expert and novice players mentioned in \cite{DeGroot1965, Reingold2001, Reingold2005}, through the investigation of subconscious change in brain activity found in experts, due to the recognition of a chess board. 
\end{itemize}

In addition, time segmentation was introduced, aiming to capture time-domain importance. The following three types of time segments were proposed:
\begin{itemize}
    \item \textbf{First $X$ seconds} - As theorized in \cite{10sec, grootbook}, the main difference between expert and novice players is seen in the first few seconds of a chess puzzle, during board recognition. 
    \item \textbf{Last $Y$ seconds} - Aims to analyse if EEG signals present right before the chosen move is made, carry significance by representing participant assessment of the planned moves, as seen in \cite{Rocha}.
    \item \textbf{Last $T$ seconds until $U$ seconds} - Aims to extend the above-mentioned time segment to include a further $U$ seconds prediction before the first move is made.
\end{itemize}

The values of $X$, $Y$, $T$ and $U$ were optimized to maximise absolute log odds-ratio provided by a GLMM analysis. Odd-ratios are an unstandardised effect size measure recommended for GLMM in \cite{oddratio}. The GLMM used a bound optimization by quadratic approximation (BOBYQA optimizer) \cite{BOBYQA} with the participant number as a random effect and puzzle difficulty (which can be found in Table \ref{chess_puzzle_table}) as a covariate. The GLMM was applied to each feature individually and the results of the optimization can be found in Section \ref{sec:time_seg}. 

Due to the limited number of data points (383) when compared to the number of possible features, minimum redundancy - maximum relevance (mRMR) feature selection process was applied \cite{mrmr}. The mRMR algorithm selects features based on their individual and combined predictive power, factoring in relative redundancy. Therefore, aiming to capture the most significant aspects of the data. The algorithm has shown positive results in \cite{safari2024mental}, which utilized mRMR to select features for EEG mental workload classification. As a compromise between the limited data points and feature variety/dimensionality, the top 40 features were selected. Hence, five feature sets were created, each taking the Top-40 feature across both Trial-only and Difference in their respective time segment: Full features set (uses the entire trial duration), First features set (uses first $X$ seconds), Last features set (uses last $Y$ seconds), Until features set (uses last $T$ seconds until $U$ seconds) and All features set (uses all time segmentations). Note, the All features set would be used to test the significance of features using GLMM and SHAP contribution analysis. The All features set can be seen in Section \ref{sec:glmm}.

Figure \ref{fig:FE-diagram} shows a flowchart summarizing the entire data feature extraction process. The feature extraction process pipeline was implemented in Python using the following packages: \texttt{Numpy}, \texttt{Pandas}, \texttt{MNE}, \texttt{Sklearn}, \texttt{lme4}, \texttt{rpy2} and \texttt{mrmr-selection}.

\subsection{Machine Learning}
\begin{figure}[!t]
    \centering
    \includegraphics[width=1\linewidth,trim=70 0 0 0, clip]{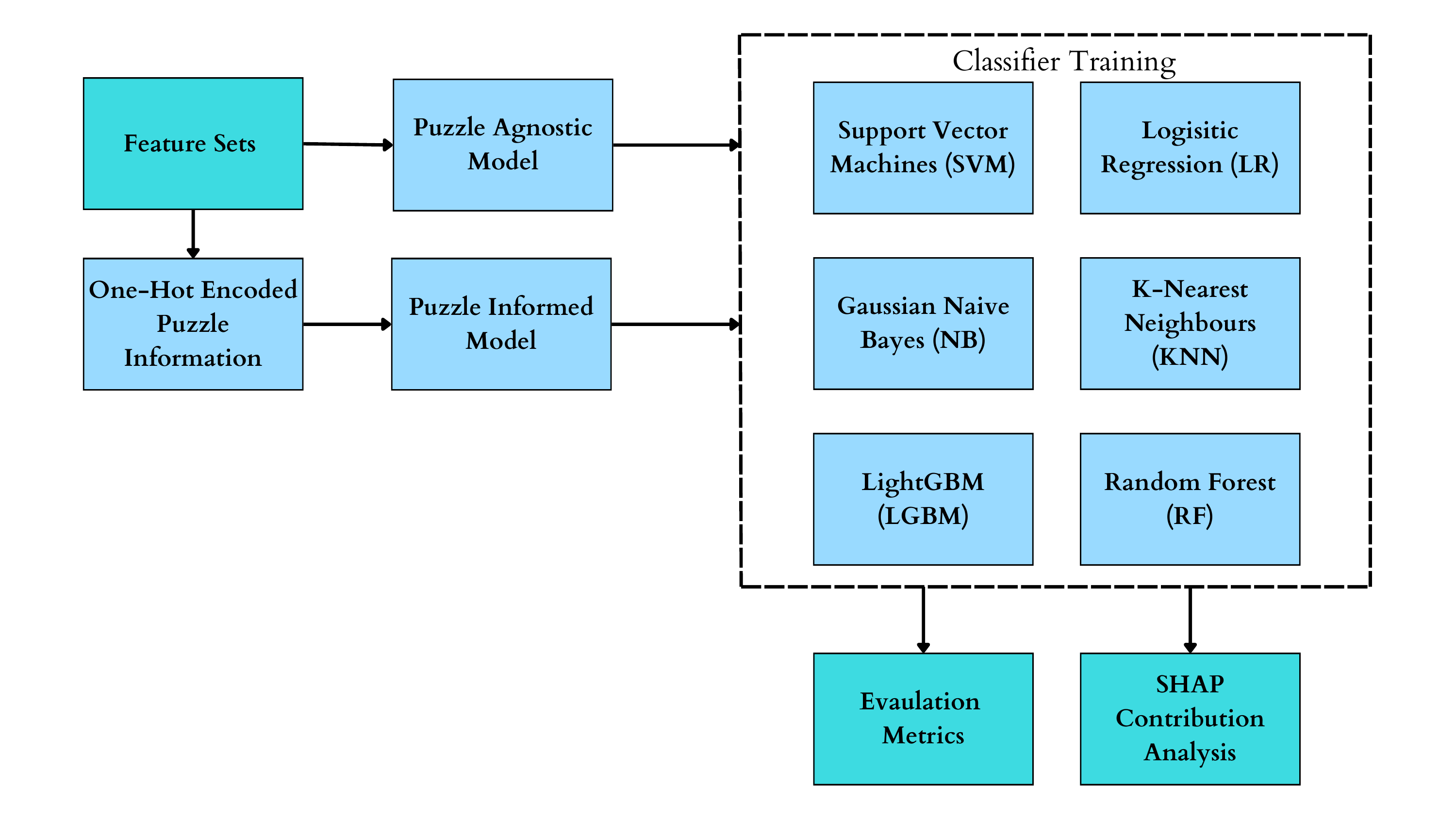}
    \caption{Flowchart visualising the machine learning pipeline.}
    \label{fig:ml_flowcchart}
\end{figure}

Based on previous literature, six classifiers were tested: Logistic Regression, Support Vector Machines, Random Forest, Gaussian Naive Bayes, K-Nearest Neighbour and LightGBM. The advantages and disadvantages of each classifier related to EEG-based predictions can be found in Table \ref{tab:classifier_comparison} in the Appendix. In addition, two types of models were created;
\begin{enumerate}
    \item \textbf{Puzzle Agnostic} - A generalized model which only has 40 features, with no additional puzzle-related information. 
    \item \textbf{Puzzle Informed} - Combines the EEG feature set with one-hot encoded puzzle information features. Therefore, the model can adjust the weights/importance of features depending on which puzzle it is predicting for.
\end{enumerate}
The training procedure for both Puzzle Agnostic and Puzzle Informed models used a "Leave one group out" method. Given a feature set, the 383 data points are partitioned by participant number. During each iteration, two participants are reserved for the testing set (representing $\approx 11\%$ of the data). The rest of the data points are used as the training set. The classifiers were then trained on the training set with hyperparameter selection using a randomised parameter search from a pre-determined grid. The results were evaluated using a nested leave-one-out cross-validated accuracy on the training set. Note, accuracy was selected as the optimisation metric due to the equal importance of being able to predict both successful and unsuccessful puzzle attempts. In addition to the dataset being well balanced. The resulting best classifier was then used to predict the outcomes for the two participants in the testing set. This process continued iteratively, until all participants had been predicted for. The accuracy, precision, recall and F1 metrics were then calculated relative to all participant predictions. Since the final results depended on which two participants were selected for the testing set in each iteration, the process was repeated 10 times with the participant order randomly shuffled. Therefore, the final metrics are the average and standard deviation across the 10 repeats. Although computationally expensive, this approach ensures fair results by preventing data leakage across participants and minimising overfitting.


The prediction results across all feature sets can be seen in Section \ref{ml_results_sec}. The baseline values for the Puzzle Agnostic model represent a classifier which predicts the most common class across the entire dataset (1/successful). The baseline values for the Puzzle Informed represent a classifier which predicts the most common class for a specific puzzle. Overall, the baseline values answer how well a specific model type can predict when ignoring all EEG data. Consequently, any significant improvements over the baseline values come as the direct result of the EEG features.

Finally, SHAP (SHapley Additive exPlanations) contribution analysis \cite{SHAP} was performed on all three model types. The purpose of SHAP is to assign a contribution value to each feature, signifying its impact on the prediction of the model. Higher values imply a stronger effect, while the direction of the effect is given by the orientation of feature value spread. Note, raw SHAP values can not be compared between Puzzle Agnostic and Informed models, as they are calculated relative to the classifier. The classifiers used in SHAP contribution models were trained on all available data, not just the testing set, as preventing overfitting was not a concern. The SHAP sample dataset size was set to 50 as a compromise between speed and accuracy. In addition, SHAP contribution models were also run individually on each puzzle to examine potential brain activation differences across varying puzzles.

Figure \ref{fig:ml_flowcchart} shows a flowchart summarizing the entire machine learning pipeline. The machine learning pipeline was implemented in Python using the following packages: \texttt{Numpy}, \texttt{Pandas}, \texttt{SKlearn}, \texttt{Lightgbm}, \texttt{SHAP}
 
\section{Results}
\subsection{Prediction Analysis}
\subsubsection{Feature Sets}
\label{ml_results_sec}
Table \ref{tab:fs_agnostic_model_performance} contain the prediction results across all five feature sets for the two model types. Overall, every feature set prediction accuracy exceeded their corresponding baseline, providing strong evidence for the possibility of EEG-based chess prediction, even in the most challenging settings, such as the Until features set. Moreover, Logistic regression was the dominant classifier across nearly every feature set and model combination. The best results using the All features set was an accuracy of 70.7 ± 0.9 \% for Puzzle Agnostic model and 73.5 ± 1.3 \% for Puzzle Informed model, both using LR. Note, Table \ref{tab:agnostic_model_performance} showcase a further breakdown of results using the All features set across every classifier.

\begin{table*}[!t]
\centering
\caption{Puzzle Agnostic and Puzzle Informed model performance across different feature sets}
\label{tab:fs_agnostic_model_performance}
\begin{tabular}{cccccc}
\hline
Feature Set & Best Classifier & Accuracy & Precision & Recall & F1-score \\
\hline
\multicolumn{6}{c}{\textbf{Puzzle Agnostic Model}} \\
\hline
No EEG & Baseline & 53.0 \%& 53.0 \%& 100.0 \%& 69.3 \%\\
\hline
\rowcolor{gray!15}
Full & KNN & 63.6 ± 1.2 \%& 62.0 ± 0.7 \%& 81.0 ± 2.5 \%& 70.2 ± 1.3 \%\\
First & LR & 62.8 ± 1.3  \%& 64.6 ± 1.6 \%& 66.0 ± 1.7 \%& 65.3 ± 1.0 \%\\
\rowcolor{gray!15}
Last & NB & 68.8 ± 0.8 \%& 68.7 ± 1.0  \%& 75.6 ± 1.2 \%& 72.0 ± 0.6 \%\\
Until & LR & 65.5 ± 1.2 \%& 66.8 ± 1.5 \%& 69.3 ± 1.7 \%& 68.0 ± 0.9 \%\\
\hline
\rowcolor{gray!15}
All & LR & 70.7 ± 0.9 \%& 71.3 ± 1.0  \%& 74.9 ± 0.8  \%& 73.0 ± 0.8 \%\\
\hline
\multicolumn{6}{c}{\textbf{Puzzle Informed Model}} \\
\hline
No EEG & Baseline & 65.0 \%& 67.3 \%& 66.0 \%& 66.7 \%\\
\hline
\rowcolor{gray!15}
Full & LR & 65.6 ± 0.8 \%& 66.9 ± 0.8 \%& 69.5 ± 1.2 \%& 68.2 ± 0.8 \%\\ 
First & LR & 66.6 ± 0.7  \%& 67.6 ± 0.7 \%& 71.1 ± 1.3 \%& 69.3 ± 0.7 \%\\ 
\rowcolor{gray!15}
Last & NB & 67.5 ± 0.9  \%& 68.0 ± 1.0 \%& 73.2 ± 0.8 \%& 70.5 ± 0.7 \%\\
Until & LR & 67.6 ± 2.1  \%& 69.3 ± 1.9 \%& 69.6 ± 2.8  \%& 69.5 ± 2.2 \%\\
\hline
\rowcolor{gray!15}
All & LR & 73.5 ± 1.3 \%& 73.9 ± 1.5 \%& 77.4 ± 0.9 \%& 75.6 ± 1.0 \%\\
\hline
\end{tabular}
\end{table*}



\begin{table*}[!t]
\centering
\caption{Puzzle Agnostic and Puzzle Informed model performance across all classifiers on All features set. Best metrics are marked in \textbf{bold}.}
\label{tab:agnostic_model_performance}
\rowcolors{2}{gray!15}{white}
\begin{tabular}{lcccc}
\hline
Model & Accuracy & Precision & Recall & F1-score \\
\hline
\multicolumn{5}{c}{\textbf{Puzzle Agnostic Model}} \\
\hline
Baseline & 53.0 \%& 53.0 \%& 100.0 \%& 69.3 \%\\
\hline
LR   & \textbf{70.7 ± 0.9} \%  & \textbf{71.3 ± 1.0} \% & 74.9 ± 0.8 \% & 73.0 ± 0.8 \%\\
SVM  & 67.6 ± 1.6 \% & 67.4 ± 1.5 \% & 75.5 ± 1.6 \%  & 71.2 ± 1.4 \%\\
KNN  & 69.1 ± 1.2 \% & 65.9 ± 1.1 \%  & \textbf{86.3 ± 1.6} \% & 74.7 ± 0.9 \%\\
NB   & 69.8 ± 0.6 \%  & 69.3 ± 0.7 \% & 77.1 ± 0.9 \% & \textbf{73.0 ± 0.5} \%\\
RF   & 66.2 ± 0.6 \% & 67.8 ± 0.6 \% & 69.1 ± 1.0 \% & 68.4 ± 0.7 \%\\
LGBM & 65.6 ± 1.2 \% & 66.5 ± 1.2 \% & 70.7 ± 1.9 \% & 68.5 ± 1.2 \%\\
\hline
\multicolumn{5}{c}{\textbf{Puzzle Informed Model}} \\
\hline
Baseline & 65.0 \%& 67.3 \%& 66.0 \%& 66.7 \%\\
\hline
LR   & \textbf{73.5 ± 1.3} \%   & \textbf{73.9 ± 1.5} \% & 77.4 ± 0.9 \% & \textbf{75.6 ± 1.0} \% \\
SVM  & 70.8 ± 0.8 \%   & 70.6 ± 0.8 \% & 77.1 ± 1.3 \% & 73.7 ± 0.8 \%\\
KNN  & 69.0 ± 0.9 \% & 66.4 ± 0.9 \% & \textbf{84.2 ± 1.4} \% & 74.2 ± 0.6 \%\\
NB   & 69.2 ± 1.1 \%  & 69.8 ± 1.1 \%  & 73.8 ± 1.2 \% & 71.8 ± 1.0 \%\\
RF   & 67.3 ± 1.8 \%  & 68.6 ± 1.5 \% & 70.7 ± 2.3 \% & 69.6 ± 1.8 \%\\
LGBM & 65.6 ± 1.2 \% & 66.5 ± 1.2 \% & 70.7 ± 1.9 \% & 68.5 ± 1.2 \%\\
\hline
\end{tabular}
\end{table*}

\subsubsection{Analysis across Skill Categories}
\begin{figure}[!t]
    \centering
    \includegraphics[width=0.9\linewidth]{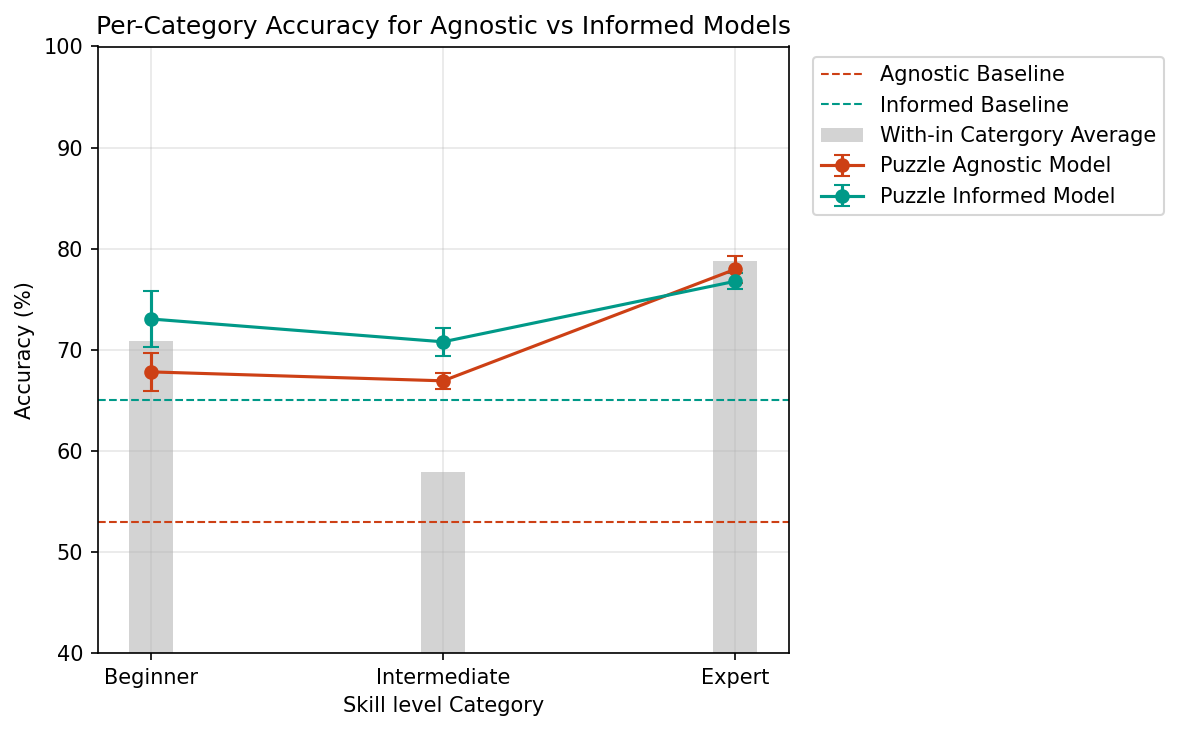}
    \caption{Accuracies for Puzzle Agnostic and Informed model separated by Skill level category}
    \label{fig:cat_accuracy}
\end{figure}

For further analysis, Figure \ref{fig:cat_accuracy} separates the prediction accuracies based on participant skill level categories defined during data gathering. The with-in Category average represent the accuracy achieved by predicting the most common class with-in a skill level. Note, that the models never see any participant or "skill level" labels, just the EEG features and the puzzle outcome.

\subsection{Feature Analysis}
\subsubsection{Time Segmentation Tuning}
\label{sec:time_seg}
\begin{figure}[!t]
    \centering
    \includegraphics[width=0.9\linewidth]{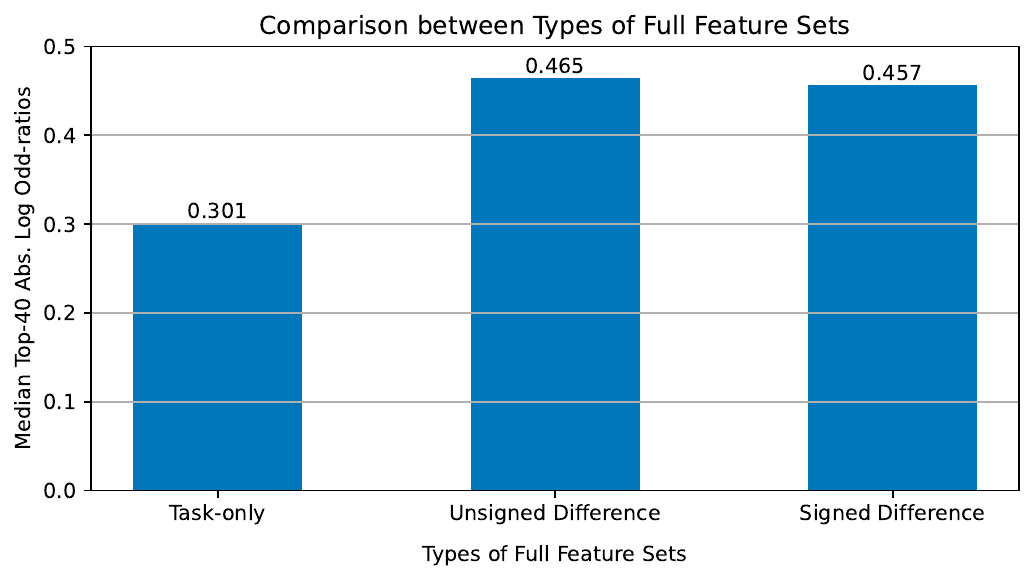}
    \caption{Comparison between Types of Full Feature Sets}
    \label{fig:full_time_seg}
\end{figure}

\begin{figure}[!t]
    \centering
    \includegraphics[width=0.49\linewidth]{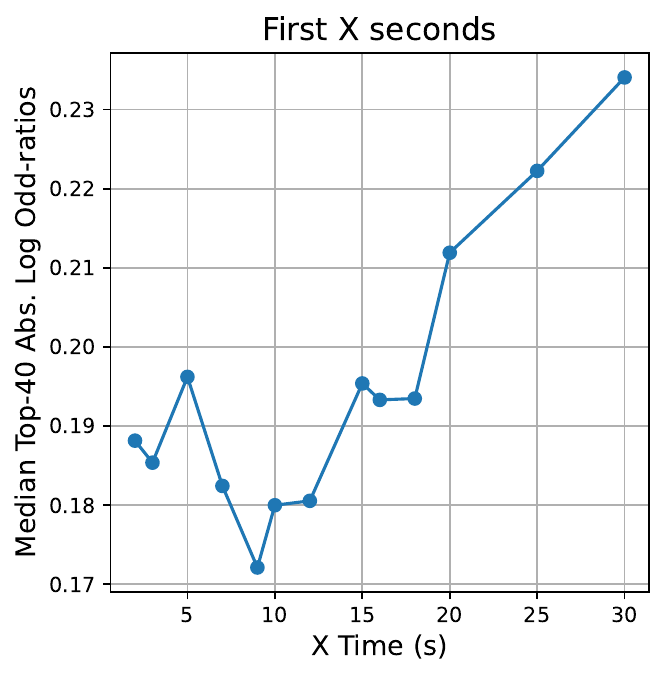}\hfill
    \includegraphics[width=0.49\linewidth]{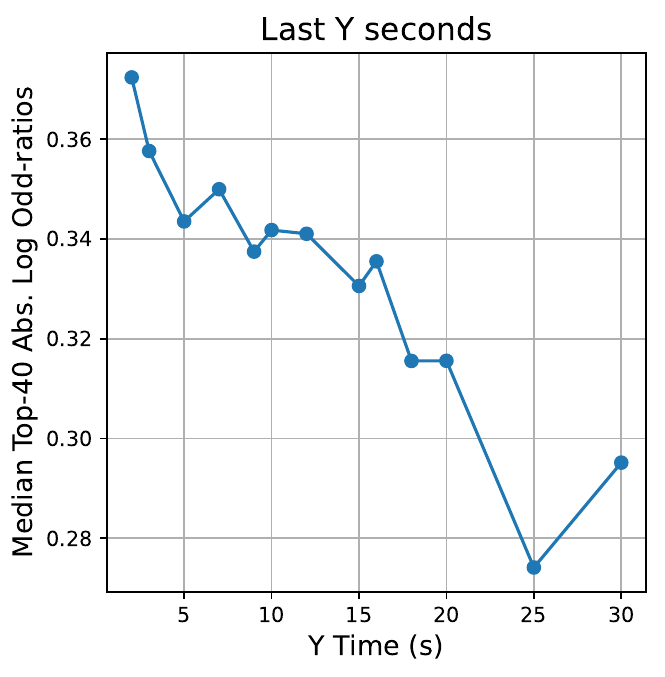}\\[4pt]
    \includegraphics[width=0.49\linewidth]{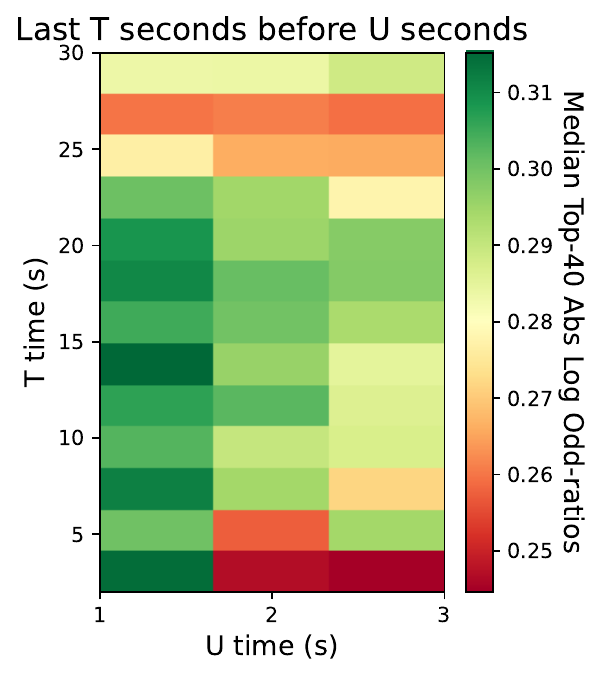}
    \caption{Evaluation of Feature Time Segmentation of Task-only Features}
    \label{fig:AF_time_seg}
\end{figure}

\begin{figure}[!t]
    \centering
    \includegraphics[width=0.49\linewidth]{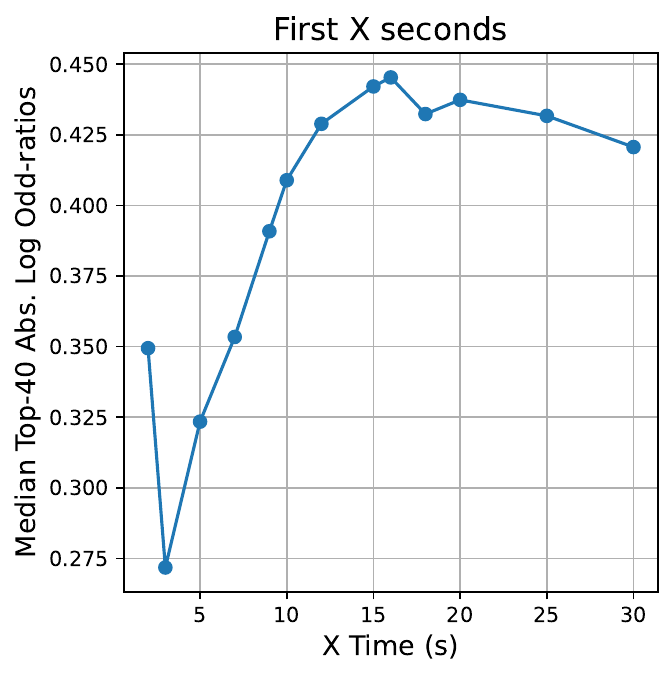}\hfill
    \includegraphics[width=0.49\linewidth]{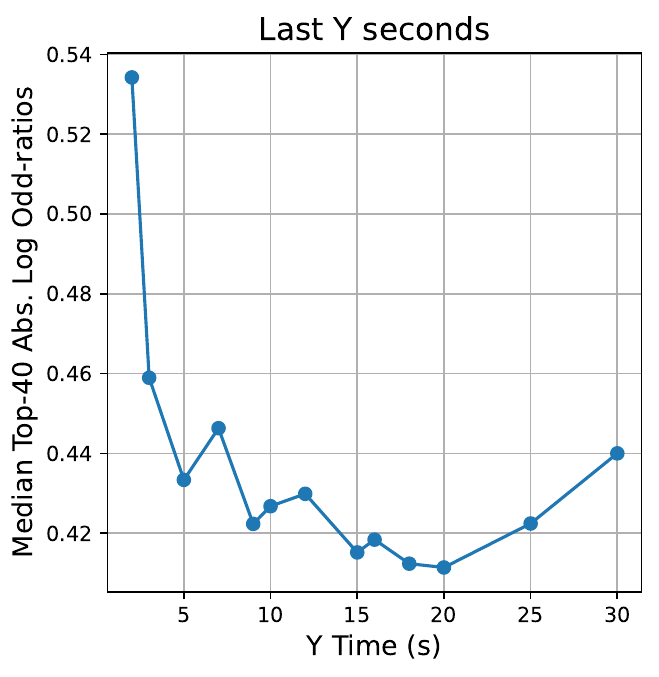}\\[4pt]
    \includegraphics[width=0.49\linewidth]{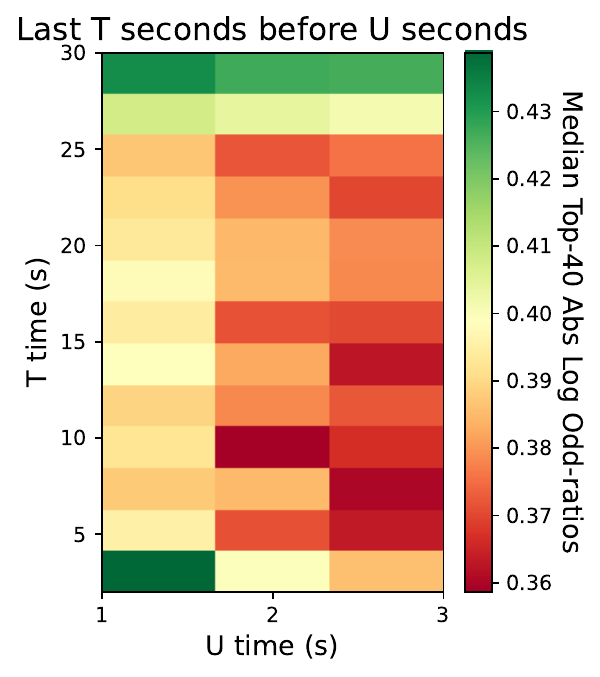}
    \caption{Evaluation of Feature Time Segmentation of Unsigned Difference Features}
    \label{fig:DF_time_seg}
\end{figure}

\begin{figure}[!t]
    \centering
    \includegraphics[width=0.49\linewidth]{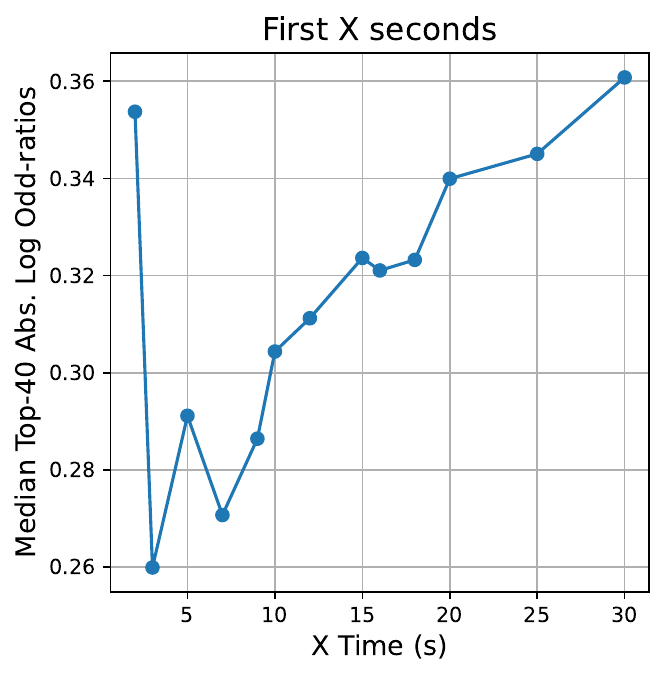}\hfill
    \includegraphics[width=0.49\linewidth]{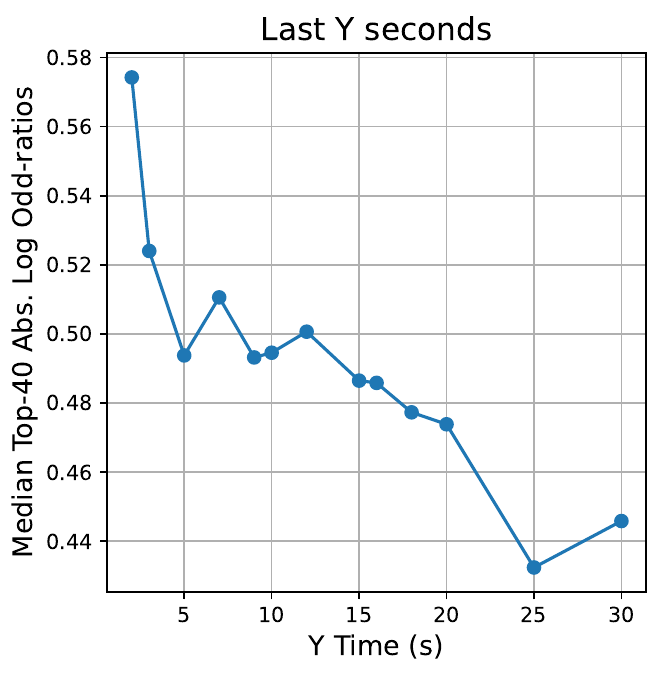}\\[4pt]
    \includegraphics[width=0.49\linewidth]{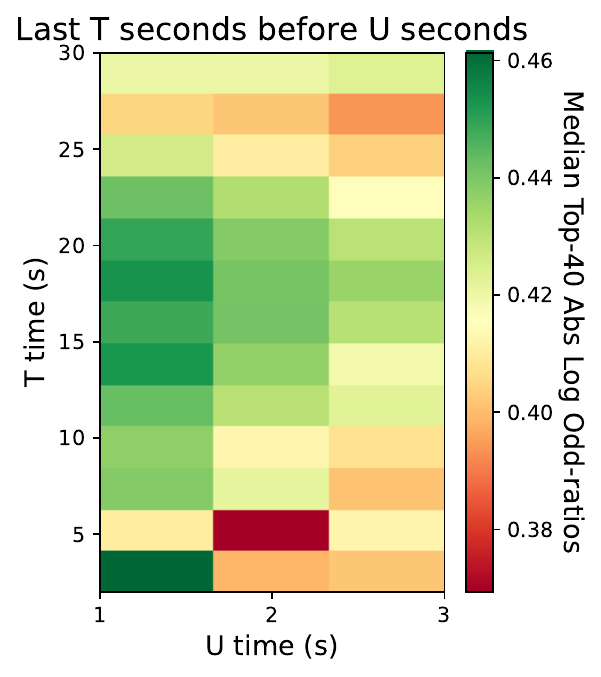}
    \caption{Evaluation of Feature Time Segmentation of Signed Difference Features}
    \label{fig:SDF_time_seg}
\end{figure}

Figure \ref{fig:full_time_seg} compares the "Full" features across different extraction methodologies. Showcasing the clear advantage of the difference-based approach, with a slight favour to Unsigned. In addition, Figures \ref{fig:AF_time_seg} - \ref{fig:SDF_time_seg} showcase the results of time segmentation hyperparameter tuning for the Task-only, Signed Difference and Unsigned Difference Features. Note, since the GLMM was applied individually for each feature, the median absolute log odds-ratio of the top 40 out of 256 features was used. A cutoff of 40 was decided upon based on the mRMR being able to select a maximum of 40 features from a single feature set. For the first $X$ seconds, Task-only and Signed Difference performed best at $X = 30$, while Unsigned Difference preferred a shorter window of $X = 16$, outperforming both. In addition, both difference feature show local peaks at $X = 2$. For the last $Y$ seconds, all feature types favoured $Y = 2$, with Signed Difference giving the strongest result. For the last $T$ seconds until $U$ seconds, both difference features peaked at $T = 2$, $U = 1$, with Signed again outperforming Unsigned. Conversely, Task-only preferred a longer window ($T = 10$, $U = 1$) and performed worst overall. Based on these results, we use Unsigned Difference for ``First $X$'' features, and Signed Difference for both ``Last $Y$'' and ``Last $T$ seconds until $U$'' features.



\subsubsection{Generalized Linear Mixed Model Analysis}
\label{sec:glmm}
\begin{figure}[!t]
    \centering
    \includegraphics[width=0.83\linewidth]{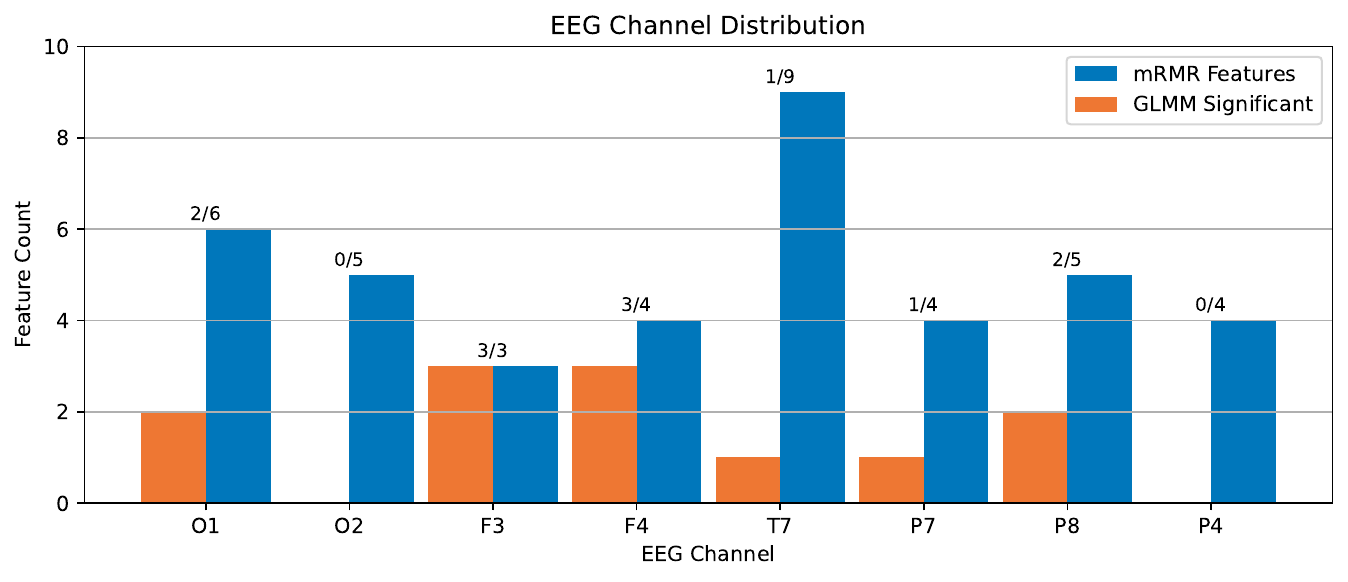}
    \caption{Distribution of GLMM significant features, from mRMR selection, across EEG channels}
    \label{fig:channel_dist}
\end{figure}

\begin{figure}[!t]
    \centering
    \includegraphics[width=0.83\linewidth]{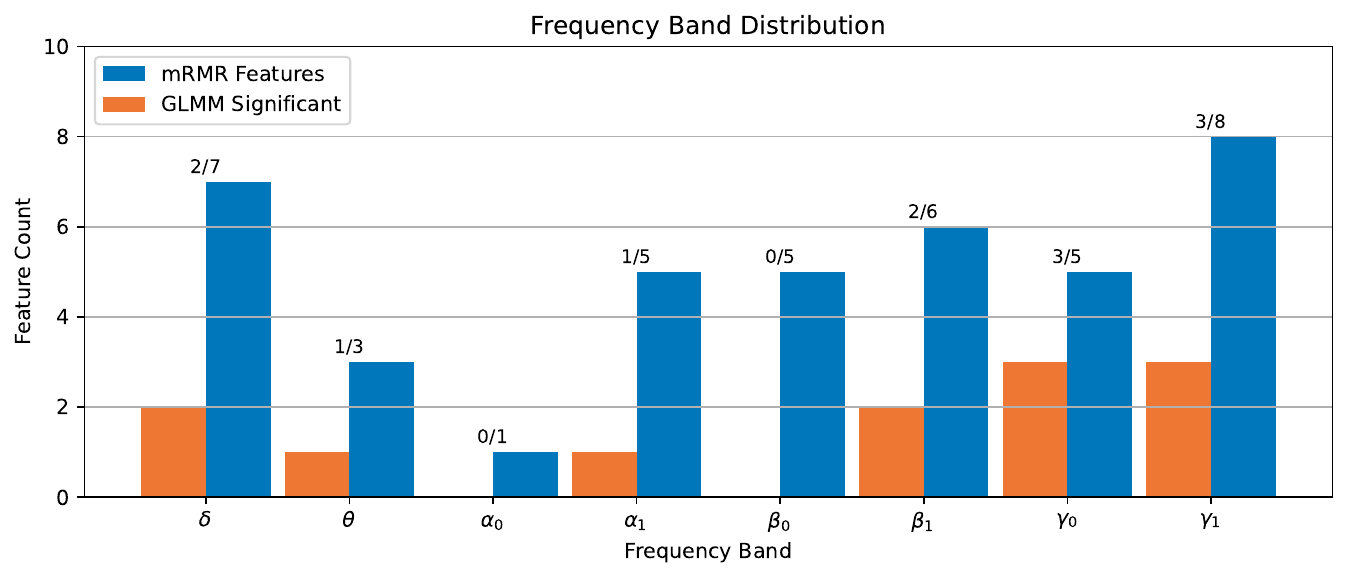}
    \caption{Distribution of GLMM significant features, from mRMR selection, across frequency bands}
    \label{fig:freq_dist}
\end{figure}

\begin{figure}[!t]
    \centering
    \includegraphics[width=0.83\linewidth]{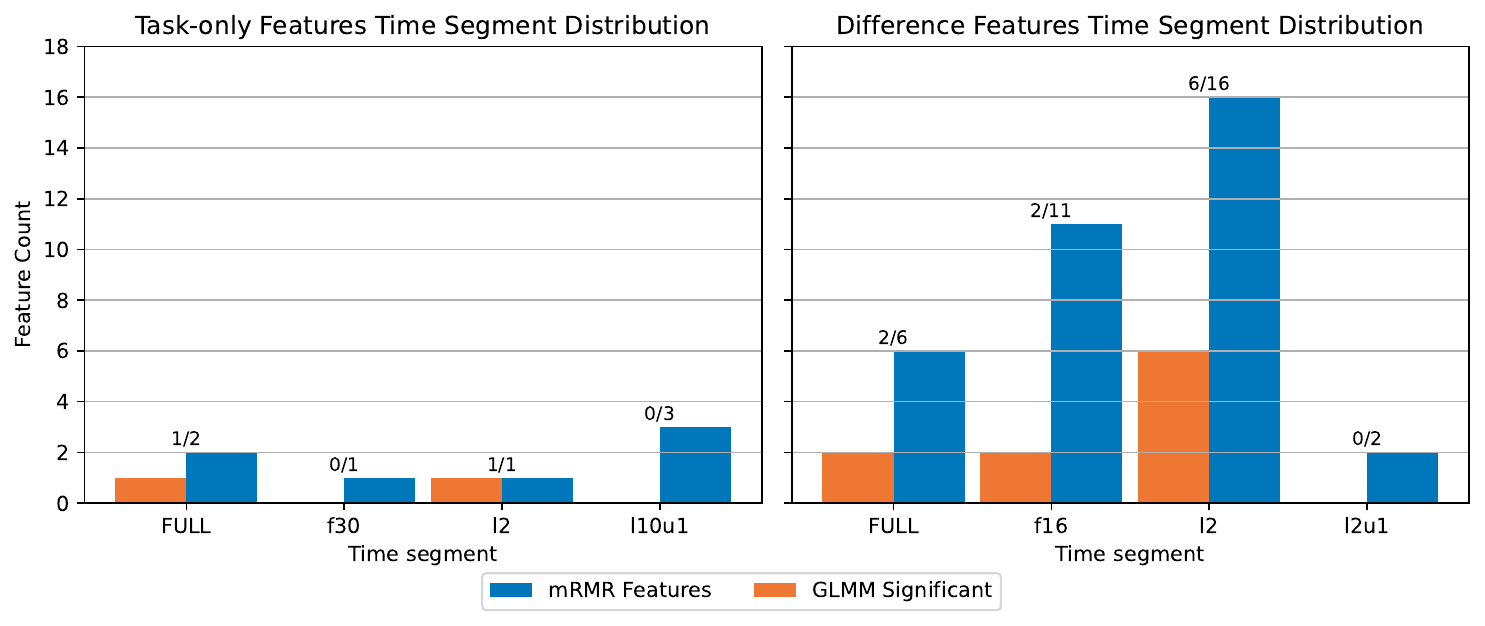}
    \caption{Distribution of GLMM significant features, from mRMR selection, across time segmentations}
    \label{fig:ts_dist}
\end{figure}

A GLMM was applied to the 40 features in the All features set. Tables \ref{tab:glmm_results_df} - \ref{tab:glmm_results_to}  contains the coefficient and Holm-correct p-value results. Out of the 40 mRMR features, 7 were task-only, and 33 were Difference. A total of 12/40 were deemed significant by the GLMM using a $0.05$ significance level. Figure \ref{fig:channel_dist} showcases the distribution of selected channels chosen by the mRMR and found significant by the GLMM. Although, mRMR considered T7 the dominate channel, the GLMM preferred the F3 and F4 electrodes. Other lesser GLMM significant channels include: P8, O1, T7, P7. Likewise, Figure \ref{fig:freq_dist} showcases the distribution of frequency bands. The predominant frequencies were $\gamma_0$ and $\gamma_1$ with 3/5 and 3/8 feature significant respectively. Moreover, a trend towards the extreme ends of the examined frequency spectrum is observed. Finally, Figure \ref{fig:ts_dist} presents a breakdown between the time segmentations of Task-only and Difference features. Difference features are substantially more prevalent than Task-only features, with the last 2 seconds showing the greatest difference in puzzle solving success, with 6/16 features significant.


\begin{table}[!t]
\centering
\caption{GLMM results for Difference features based on the "All features set" using Holm-corrected $p$-values. Significant results ($p\leq0.05$) are marked in \textbf{bold}.}
\label{tab:glmm_results_df}
\rowcolors{2}{gray!15}{white}
\begin{tabular}{lrr}
\toprule
Feature Name & Coefficient ($\beta$) & Corrected $p$-value \\
\midrule
\hiderowcolors
\multicolumn{3}{c}{\textbf{Difference Features}} \\
\showrowcolors
\midrule
\textbf{(Full) O1 $\gamma_1$ max} & \textbf{-0.621} & \textbf{0.010} \\
\textbf{(Full) O1 $\gamma_0$ max} & \textbf{-0.600} & \textbf{0.017} \\
(Full) O1 $\gamma_1$ mean & -0.456 & 0.235 \\
(Full) O1 $\alpha_1$ std & -0.301 & 0.421 \\
(Full) T7 $\alpha_1$ max & -0.533 & 0.114 \\
(Full) T7 $\delta$ std & -0.116 & 0.549 \\
\midrule
\textbf{(f16) F4 $\gamma_0$ mean} & \textbf{-0.830} & \textbf{0.005} \\
\textbf{(f16) F4 $\beta_1$ mean} & \textbf{-0.787} & \textbf{0.005} \\
(f16) O2 $\beta_1$ max & -0.434 & 0.182 \\
(f16) O2 $\beta_0$ mean & -0.324 & 0.405 \\
(f16) P4 $\gamma_1$ mean & -0.343 & 0.405 \\
(f16) P7 $\beta_0$ mean & -0.460 & 0.165 \\
(f16) P7 $\beta_1$ max & -0.435 & 0.194 \\
(f16) P8 $\gamma_0$ mean & -0.627 & 0.053 \\
(f16) P8 $\gamma_1$ mean & -0.564 & 0.065 \\
(f16) T7 $\beta_1$ min & -0.498 & 0.108 \\
(f16) T7 $\alpha_1$ max & 0.211 & 0.549 \\
\midrule
\textbf{(l2) F3 $\theta$ min} & \textbf{-0.474} & \textbf{0.025} \\
\textbf{(l2) F4 $\gamma_1$ min} & \textbf{-0.695} & \textbf{0.010} \\
(l2) O1 $\gamma_0$ mean & -0.418 & 0.194 \\
(l2) O1 $\gamma_1$ mean & -0.382 & 0.244 \\
(l2) O2 $\theta$ min & -0.365 & 0.189 \\
(l2) O2 $\beta_0$ std & 0.629 & 0.194 \\
(l2) P4 $\gamma_1$ min & -0.473 & 0.099 \\
\textbf{(l2) P7 $\gamma_1$ min} & \textbf{-0.730} & \textbf{0.003} \\
(l2) P7 $\delta$ min & -0.365 & 0.185 \\
\textbf{(l2) P8 $\delta$ min} & \textbf{-0.525} & \textbf{0.017} \\
\textbf{(l2) P8 $\delta$ mean} & \textbf{-0.548} & \textbf{0.025} \\
\textbf{(l2) T7 $\beta_1$ min} & \textbf{-0.538} & \textbf{0.029} \\
(l2) T7 $\delta$ mean & -0.294 & 0.381 \\
(l2) T7 $\delta$ min & -0.268 & 0.405 \\
\midrule
(l2u1) O2 $\beta_0$ std & 0.629 & 0.194 \\
(l2u1) T7 $\alpha_1$ max & -0.315 & 0.421 \\
\bottomrule
\end{tabular}
\end{table}

\begin{table}[!t]
\centering
\caption{GLMM results for Task-only features based on the "All features set" using Holm-corrected $p$-values. Significant results ($p\leq0.05$) are marked in \textbf{bold}.}
\label{tab:glmm_results_to}
\rowcolors{2}{gray!15}{white}
\begin{tabular}{lrr}
\toprule
Feature Name & Coefficient ($\beta$) & Corrected $p$-value \\
\midrule
\multicolumn{3}{c}{\textbf{Task-only Features}} \\
\midrule
\textbf{(Full) F3 $\alpha_1$ max} & \textbf{-0.418} & \textbf{0.039} \\
(Full) P4 $\delta$ max & -0.324 & 0.189 \\
\midrule
(f30) T7 $\alpha_0$ max & 0.240 & 0.401 \\
\midrule
\textbf{(l2) F3 $\gamma_0$ mean} & \textbf{-0.416} & \textbf{0.039} \\
\midrule
(l10u1) F4 $\theta$ min & -0.366 & 0.087 \\
(l10u1) P4 $\beta_0$ min & -0.320 & 0.189 \\
(l10u1) P8 $\beta_1$ min & -0.340 & 0.152 \\
\bottomrule
\end{tabular}
\end{table}


\subsubsection{SHAP Contribution Analysis}
\label{sec:shap}
\begin{figure}[!t]
    \centering
    \includegraphics[width=1\linewidth]{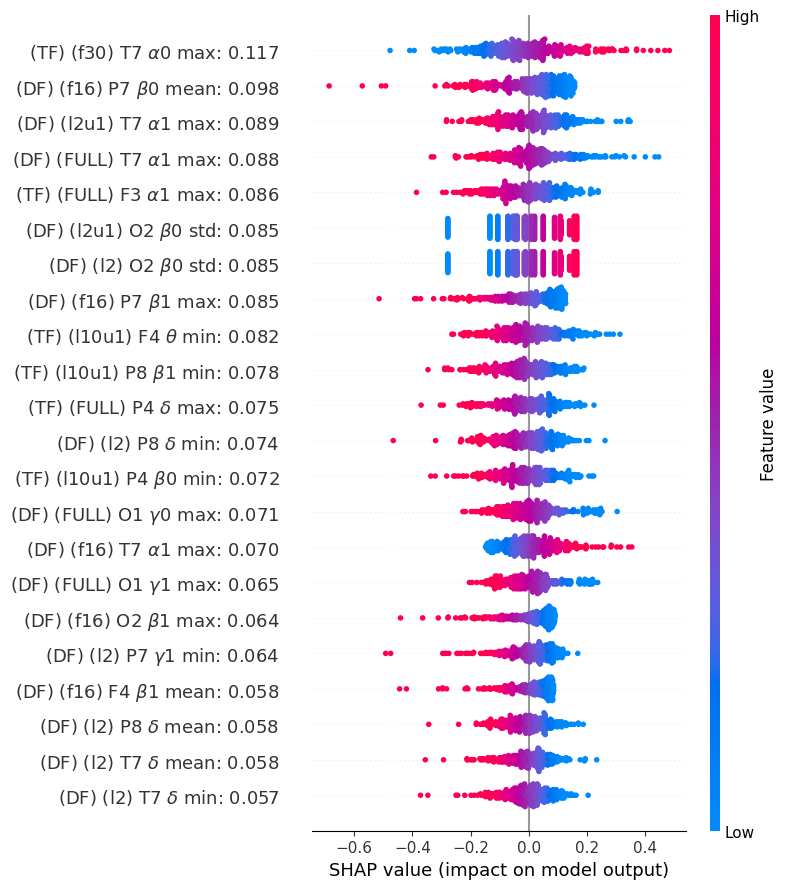}
    \caption{SHAP Contribution Summary Plot for the Top-22 feature in the Puzzle Agnostic model using LR trained on the All features set. The mean absolute SHAP value for each feature is shown after the ":".}
    \label{fig:ag_shap}
\end{figure}

\begin{figure}[!t]
    \centering
    \includegraphics[width=1\linewidth]{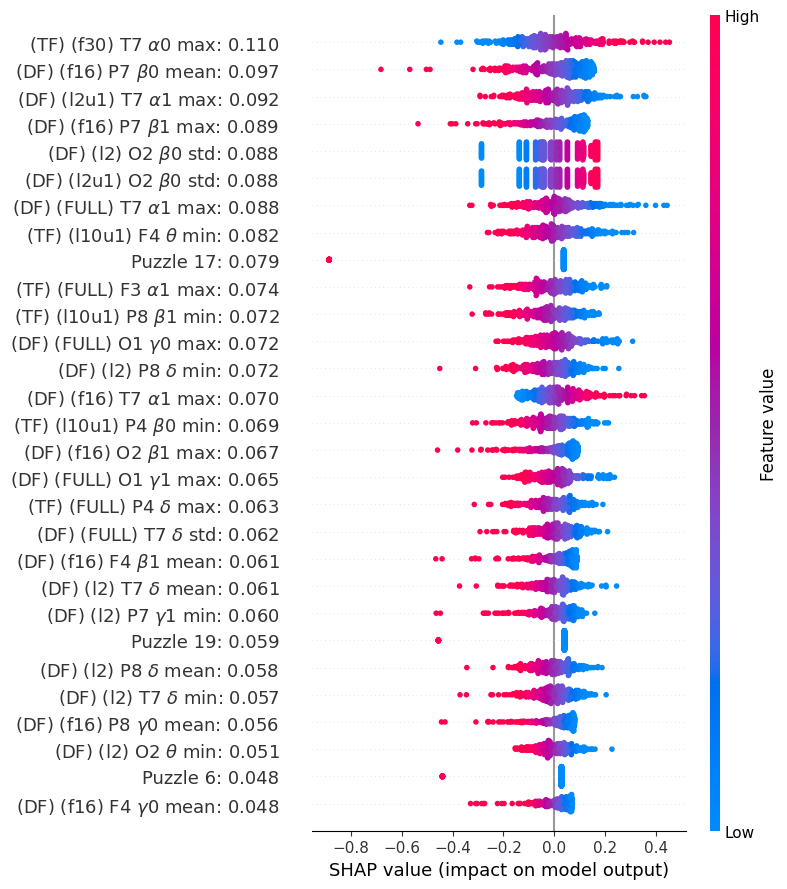}
    \caption{SHAP Contribution Summary Plot for the Top-20 feature in the Puzzle Agnostic model using LR trained on the All features set. The mean absolute SHAP value for each feature is shown after the ":".}
    \label{fig:in_shap}
\end{figure}

\begin{figure}[!t]
    \centering
    \includegraphics[width=0.90\linewidth]{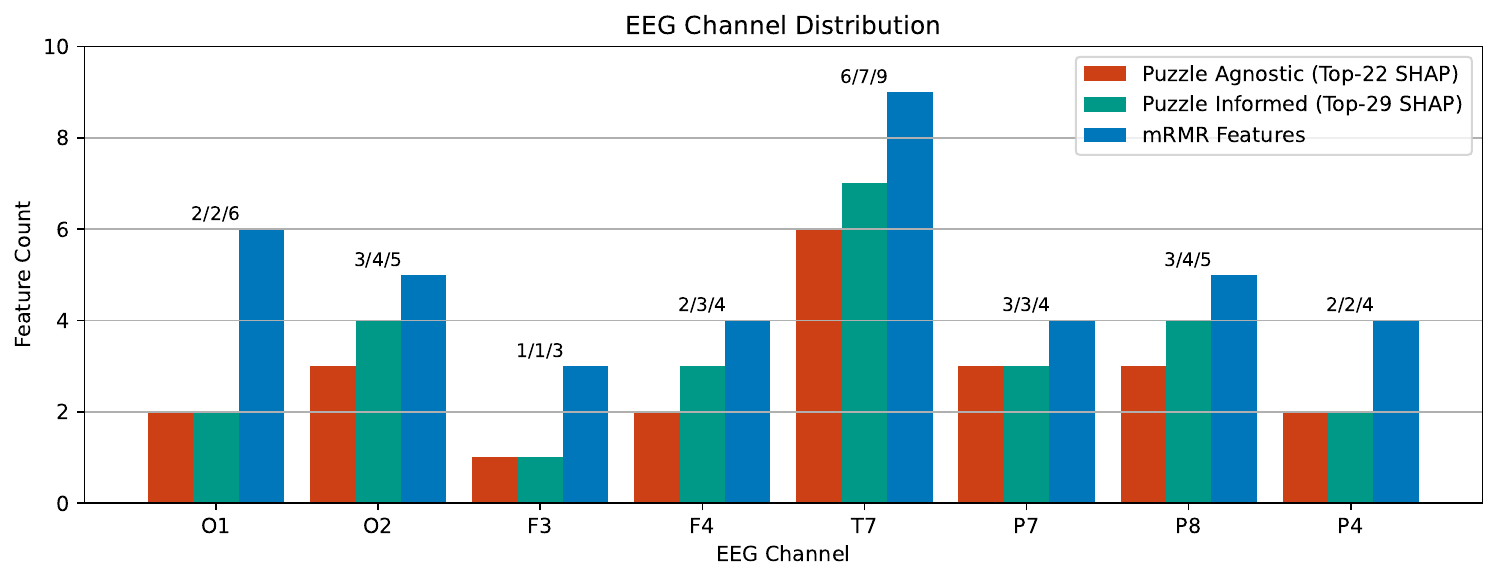}
    \caption{Distribution of Top SHAP contributing features, from mRMR selection, across EEG channels, for both models.}
    \label{fig:channel_shap_ag}
\end{figure}

\begin{figure}[!t]
    \centering
    \includegraphics[width=0.90\linewidth]{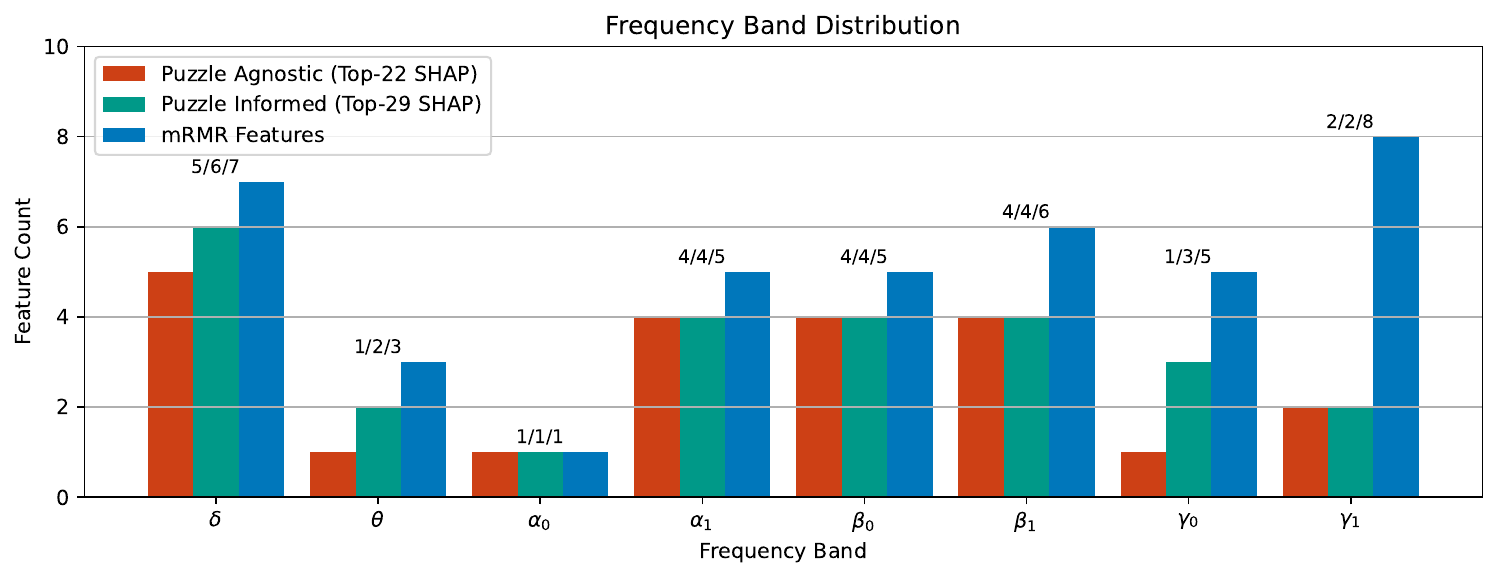}
    \caption{Distribution of Top SHAP contributing features, from mRMR selection, across frequency bands, for both models.}
    \label{fig:fre_shap_ag}
\end{figure}

\begin{figure}[!t]
    \centering
    \includegraphics[width=0.92\linewidth]{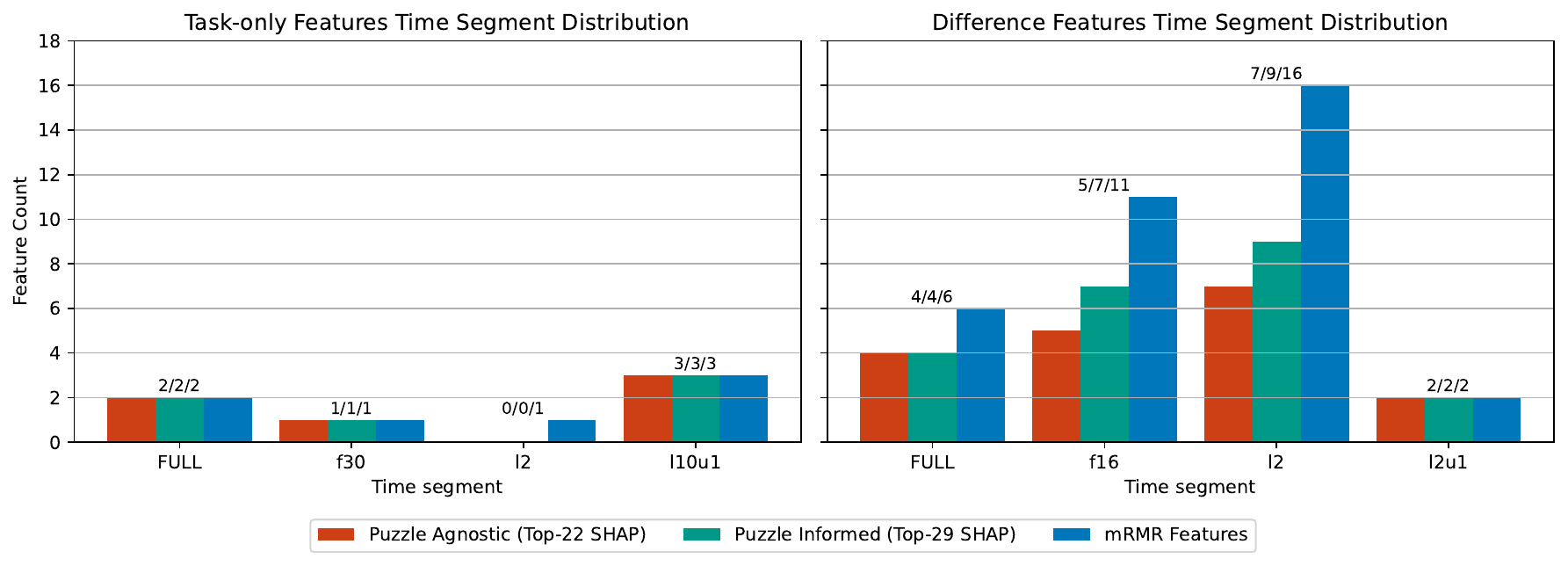}
    \caption{Distribution of Top SHAP contributing features, from mRMR selection, across time segments, for both models.}
    \label{fig:ts_shap_ag}
\end{figure}

SHAP contribution analysis was carried out on the two model types trained on the All features set using their respective best classifiers.
Figures \ref{fig:ag_shap} - \ref{fig:in_shap}  present the SHAP contribution summary plots for the Puzzle Agnostic and Puzzle Informed models, respectively. The plots contain the top-$K$ features of each model, according to their mean absolute SHAP value, whilst visualising feature value spread. Note, $K$, was picked as the number of features contributing 70\% of the total SHAP value. For the Puzzle Agnostic model, $K=22$ (22/40, 55\%) and for the Puzzle Informed model, $K=29$ (29/61, 48\%). The cumulative SHAP importance graphs can be seen in Figures \ref{fig:cum_shap_ag} - \ref{fig:cum_shap_in} in the Appendix. The "First 30 seconds of Task-only T7 $\alpha_0$ max" was the most contributing feature in both models. Furthermore, the Puzzle informed model gave significant contribution to Puzzle 17, 19 and 6 encodings. Figures \ref{fig:channel_shap_ag} - \ref{fig:ts_shap_ag} present EEG channel, frequency band and time segmentation distributions for the Top-$K$ SHAP features across both model. Demonstrating a wider and more evenly distributed selection of channels and frequency features compared to GLMM significance. Focusing more on the T7 channel, while shifting frequency importance from high gamma to the alpha-beta, 12-30Hz range. Moreover, the overall dominance of Difference based features over Task-only persists. 


Finally, Table \ref{tab:longtable}, in the Appendix, shows the top-5 SHAP contributing features for each puzzle using the best performing, Logistic regression classifier. Due to reduced generalization requirements, only the top 5 features were selected (rather than 70\% of the total SHAP value). Further supported by many puzzles had fewer than 5 features with measurable contribution. Puzzles 4, 6, 8, 12, 13, 14, 17 and 18 had no measurable EEG feature contribution when trained on separately. For clarification, this does not imply that these puzzles fail to benefit from EEG-based prediction in general. Rather, when trained individually, their SHAP contributions were not strong enough to overcome the increased class imbalance introduced by the reduced sample pool.  Hyperparameters used in above classifiers for SHAP analysis can be seen in Table \ref{tab:hp_driven} in the Appendix.






\section{Discussion}
\subsection{Channel and Frequency Feature Evaluation}
GLMM highlighted the individual significance of the F3 and F4 channels, with lesser significance for O1, T7, P7, and P8, corroborating prior research \cite{Rocha, VILLAFAINA2019140, thepersionone, Song2022ChessConnectivity, Fuentes-Garcia2019ChessTheta, VILLAFAINA2021113454}. Moreover, our study echoed \cite{Rocha} in linking high T7 activity in the final 2 seconds to unsuccessful puzzle solves/novice players. By contrast, mRMR and especially SHAP analysis (which account for feature interactions, making them a more robust assessors of complex neurological relations) revealed a much wider range of important channels, particularly at T7. Conversely, given its near-omission across all analyses, the P4 channel can be eliminated from future predictions, simplifying the setup to 7 channels.

The theta band dominance reported by \cite{VILLAFAINA2019140, Fuentes-Garcia2019ChessTheta, thepersionone} was not observed in our mRMR, GLMM, or SHAP analyses. Instead, our results align more closely with \cite{VILLAFAINA2021113454}, which found no significant difference in theta or upper beta power. This discrepancy may stem from the lack of time pressure in our study, as well as our inclusion of intermediate-level players and focus on puzzle outcomes. Factors which may not be reflected in the theta band or explored in the aforementioned works. In contrast, our study identifies delta, alpha, and beta as the most important bands (with gamma showing individual importance in GLMM). These results mirror \cite{f4}, which found increased power in these bands during high-attention tasks such as rapid number recall. However, for both delta and beta, our results showed a negative rather than a positive contribution. This can be partly explained by the association of high delta power with declarative memory \cite{TAKAHASHI20241086}, which governs conscious recall. Chess, by contrast, relies on the subconscious recall of previous games, as described by chunk theory \cite{Reingold2001,Reingold2005}, which would produce lower delta power.

The most pronounced result of this work is the superiority of Difference features over Task-only features, highlighted by their substantially higher selection in mRMR and their subsequent importance in the GLMM and SHAP analyses. Moreover, the preference for signed over unsigned differences reflects the significance of directional change over pure magnitude. Difference features align more closely with previous chess hypotheses \cite{DeGroot1965, Reingold2001, Reingold2005} proposing a cognitive shift in experts upon observing a chess board. An outlier to this trend is that both models' SHAP evaluations identified Task-only max alpha at T7 in the first 30 seconds as the most significant feature. However, we believe this reflects a wider T7-alpha pattern rather than a specific Task-only importance.

\subsubsection{T7-alpha Pattern in Chess Puzzles}
The T7-alpha pattern can be defined as a sharp increase within the first $X$ seconds (seen in the positive contribution of "(TF) (f30) T7 $\alpha_0$ max" and "(DF) (f16) $\alpha_1$ max"), followed by a sharp decrease to lower than resting-state levels (seen in negative contribution of "(DF) (FULL) $\alpha_1$ max" and "(DF) (l2u1) $\alpha_1$ max"). This pattern accounts for a large portion of SHAP contribution in determining puzzle-solving success.

A neurological explanation can be inferred from the work of Benedek et al. \cite{Benedek2011}, who asked participants to find anagrams of given words, a task that draws on prior knowledge and patterns recognition, similarly to chunk theory in chess. They found that alpha power increased during top-down tasks (where the word was masked after a few seconds) and decreased during bottom-up tasks (where the word remained visible throughout). In a chess context, top-down thinking can be understood as the exclusive reliance on recall of previous games to identify patterns which are quickly assessed from the board using a large visual span \cite{Reingold2001}. Bottom-up thinking involves scanning individual pieces and mental trial-and-error, a strategy often used by novice players requiring constant conscious assessment of the board. The alpha decrease in the final 2 seconds of the trial may thus reflect a bottom-up process of internally visualising and checking the planned moves. Players lacking sufficient past-game recall or large enough visual span would therefore not show the sharp alpha increase, while players who are unsure of or fail to assess their planned moves would not show the sharp decrease. However, these earlier alpha patterns were detected in the frontal lobe rather than at T7.

In later work, Benedek et al. \cite{Schwab2014} studied idea generation and observed a similar rise-then-fall alpha pattern in the right temporal region, though they also found a sharp alpha peak just before response, which our results did not replicate. Overall, further research is needed to determine the true shape and significance of the T7-alpha pattern in chess, and whether it reflects a genuine interaction between T7 activation and alpha power, rather than alpha power alone overlapping with other cognitive functions.

\subsubsection{Human Model of Puzzle Solving Success}
Overall, we can define a human model of puzzle solving success as a two-stage process:
\begin{enumerate}
    \item \textbf{First 16/30 seconds} - reflects initial board recognition and subsequent past game recall, consistent with Chunk theory and prior chess skill classification works \cite{10sec, grootbook}. Moreover, initial board recognition is supported by a local significance peak within the first two seconds in Difference features.
    \item \textbf{Last 2 seconds} - involves subconscious checking and internal visualisation of the planned moves, reflecting the results of \cite{Rocha} and further supported by a positive contribution of "(DF) (l2) O2 $\beta_0$ std" indicative of high utilisation of the visual cortex. 
\end{enumerate}

The addition of this latter stage likely follows directly from extending beyond skill-level classification to per-puzzle outcomes. While the first $X$ seconds may be most indicative of skill level, it alone is an insufficient predictor of outcome, as novice players sometimes solve puzzles correctly and experts sometimes fail. Highlighting the need to additionally examine pre-move brain activity to successfully model human multi-step cognition.

\subsection{Prediction Results Evaluation}
The LR classifier's surprising dominance likely stemmed from time segmentation being optimised via odds ratios from the GLMM, which favours linear, independent features and biases selection against non-linear models like RF and LightGBM. Moreover, LightGBM's underperformance is likely due to the relatively small dataset size, which causes overfitting from excessive leaf-splitting.

The transition from Puzzle Agnostic to Informed models yielded only a minimal accuracy gain ($70.7\% \rightarrow 73.5\% (+2.8\%)$). Furthermore, per-puzzle SHAP analysis showed little variance in selected features across puzzles, and Puzzles 4, 6, 8, 12, 13, 14, 17, and 18 showed no measurable EEG contribution when trained separately, as no single feature outweighed class imbalance (exaggerated by lower sample sizes). This contrasts with \cite{SUKHORUKOV2026100998}, where eye-tracking predictors showed large accuracy gains from increased puzzle information and puzzle-specific features. Therefore, EEG features may provide better abstraction and invariance to per-puzzle differences over eye tracking, due to their increased cognitive depth. Conversely, Puzzles 6, 17 and 19 encodings have shown importance in the Puzzle Informed model. However, this is caused by those puzzles having the highest data imbalances among the rest, rather than strategical differences.

The skill category analysis reveals that predictions for the novice and expert classes nearly match the category average (i.e. how well we can predict whether a person will solve a chess puzzle based solely on their skill level), demonstrating that the model has learnt to distinguish skill by the sole proxy of puzzle-solving success, an important indicator of model robustness, allowing for skill assessment on sample tasks without the need for pre-defined skill label. Additionally, predictions for intermediates significantly improve upon the within-category average and are comparable to other classes. This means the model's accuracy is not only consistent across varying skill levels but can also serve as a predictor of failure for the intermediate players (beyond their inherent skill label), who otherwise have a near 50/50 chance of success. This thereby allows for error prediction systems for learners during skill-acquisition in real-world environments.


\subsection{Machine Learning Comparisons with Prior Work}

\begin{table*}[!t]
\centering
\caption{Comparison between prior machine learning inference in literature and our work, for chess and similar multi-step games.}
\label{tab:comp_chess_ml}
\renewcommand{\arraystretch}{1.1}
\rowcolors{2}{gray!15}{white}
\begin{tabular}{p{1.5cm} p{1.5cm} p{5cm} p{1cm} p{4cm} p{0.6cm}}
\toprule
\textbf{Accuracy} & \textbf{Classifier} & \textbf{Data Type} & \textbf{Task} & \textbf{Outcome} & \textbf{Ref.} \\
\midrule
\hiderowcolors
\multicolumn{6}{c}{\textbf{Classification}} \\
\showrowcolors
\midrule
 90.0\%&  SVM& Eye Tracking, Emotion, Body posture & Chess & Skill Level Classification & \cite{Guntz2018Multimodal} \\
  78.2\% & LR & Eye Tracking & Chess & Puzzle Outcome Classification \newline \textit{(Puzzle Agnostic)}& \cite{SUKHORUKOV2026100998} \\
   80.4\% & RF & Eye Tracking & Chess & Puzzle Outcome Classification \newline \textit{(Puzzle Informed)}& \cite{SUKHORUKOV2026100998} \\
 89.1\% & RF & Eye Tracking & Chess & Puzzle Outcome Classification \newline \textit{(Puzzle Driven)}& \cite{SUKHORUKOV2026100998} \\
 85.5\%&  SVM& MRI & Chess & Skill Level Classification & \cite{Song2022ChessConnectivity} \\
 53.5\%&  RF& EEG & Chess & WorkLoad Classification & \cite{Russell2025} \\
\midrule
\hiderowcolors
\multicolumn{6}{c}{\textbf{Prediction}} \\
\showrowcolors
\midrule
70.7\%&  LR& EEG & Chess & Puzzle Outcome Prediction \newline \textit{(Puzzle Agnostic)} & Ours \\
73.5\%&  LR& EEG & Chess & Puzzle Outcome Prediction \newline \textit{(Puzzle Informed)} & Ours \\
 
\bottomrule
\end{tabular}
\end{table*}

\begin{table*}[!t]
\centering
\caption{Comparison between EEG-based machine learning results achieved by prior works and ours.}
\label{tab:comp_eeg_ml}
\renewcommand{\arraystretch}{1.1}
\rowcolors{2}{gray!15}{white}
\begin{tabular}{p{1.5cm} p{1.5cm} p{2cm} p{4cm} p{4cm} p{0.6cm}}
\toprule
\textbf{Accuracy} & \textbf{Classifier} & \textbf{Data Type} & \textbf{Task} & \textbf{Outcome} & \textbf{Ref.} \\
\midrule
\hiderowcolors
\multicolumn{6}{c}{\textbf{Classification}} \\
\showrowcolors
\midrule
 90.0\%&  KNN& EEG & CAD Software & Skill Level Classification & \cite{Baig2019} \\
 98.0\%&  KNN& EEG & "Temple Run" & Skill Level Classification &  \cite{Hafeez2021EEG}\\
 53.5\%&  RF& EEG & Chess & WorkLoad Classification & \cite{Russell2025} \\
\midrule
\hiderowcolors
\multicolumn{6}{c}{\textbf{Prediction}} \\
\showrowcolors
\midrule
 46.0\%&  DT& EEG & Rock-paper-scissors & Next Move Prediction & \cite{He2024} \\
80.4\%&  LightGBM& EEG & "Street Fighter" & Match Outcome Prediction &  \cite{MINAMI2024108351}\\
70.7\%&  LR& EEG & Chess & Puzzle Outcome Prediction \newline \textit{(Puzzle Agnostic)} & Ours \\
73.5\%&  LR& EEG & Chess & Puzzle Outcome Prediction \newline \textit{(Puzzle Informed)} & Ours \\
\bottomrule
\end{tabular}
\end{table*}

Table \ref{tab:comp_chess_ml} compares our best Puzzle Agnostic and Informed prediction results against similar chess-related classification tasks from prior literature using different feature types. Overall, our results fall within the range reported in previous work, although direct comparison is limited by differences in tasks, participants and evaluation methods. Our accuracy is higher than that reported by \cite{Russell2025}, which classified workload in chess puzzles using EEG, despite our task (puzzle outcome prediction) arguably being more challenging. This difference may be partly due to our introduction of EEG Difference features, combined with time segmentation at the specific EEG channels shown in prior work to distinguish experts from novices. Nevertheless, our results slightly lag behind eye-tracking and MRI-based methods, which may be explained by two factors. First, prediction tasks are inherently more challenging than classification tasks, and our inclusion of intermediate-level players significantly blurs the separation boundaries between classes, likely lowering accuracy but producing results more applicable to real-world scenarios. Second, our focus on interpretability excludes neural network-based feature extraction and prediction, which could offer further performance gains. Moreover, when accounting for the larger class imbalance in the Puzzle Agnostic model, our EEG models show a larger accuracy increase over the baseline than \cite{SUKHORUKOV2026100998} ($+ 17.7\%$ against $+ 14.9\%$).

Table \ref{tab:comp_eeg_ml} compares our best results against EEG-based inference in other domains from prior literature. Overall, there is a much wider spread of results, highly dependent on domain, with ours placing in the middle range. Although our prediction accuracy is lower than that presented in \cite{MINAMI2024108351} for "Street Fighter", their methodology used 63 channels with neural network-based feature extraction, which may limit consolidation and interpretability. Furthermore, chess represents a unique multi-step cognitive environment without clearly defined advantages, such as reaction time in "Street Fighter" and "Temple Run" or fine motor control in CAD software. Overall, our results are broadly in line with prior EEG-based prediction literature, although such cross-domain comparisons should be interpreted with caution.

\subsection{Limitations}
Beyond the purposeful interpretability and electrode consolidation limitations, EEG data collection presented a significant challenge. This was due to the long setup times for each participant, causing a 1.5 minute soft time limit per puzzle. Although the time limit was rarely reached, it could have still introduced subtle subconscious pressure for the participants affecting the EEG data. However, this did not result in increased theta band activity. Furthermore, 13\% of data collected was lost post-cleaning. To improve data collection and retention, dry electrodes can be used to significantly reduce setup times \cite{drywetEEG}. Moreover, data loss can be minimised through the use of live signal quality monitoring and the option to recalibrate in between puzzles. Independent Component Analysis (ICA) can be used as an effective way to remove artifacts \cite{ICA}, at the cost of using an extra reference electrode. 

Another limitation was the abstraction of an entire chess game to an $N$-step checkmate puzzle. Although it provides a contained environment with clear objectives, it may hinder the analysis of more complex brain patterns, such as grand strategy formation. In addition, it produces bias towards chess endgame brain activity. Therefore, more general "Find the best $N$ moves" puzzles
could provide a better abstraction in future work, at the cost of removing the clarity of the objective, crucial for novice/intermediate players. Finally, the binary approach to puzzle outcomes fails to capture the difference between reasonable moves and blunders, which may highlight the distinction between expert and novice players further. Therefore, a chess engine can be used to rate moves made by participants and calculate a score for each puzzle attempt. However, careful consideration is required when evaluating the sequence of multiple moves. Finally, additional experiments with gender-balanced non-chess players need to be done to validate the proposed human model.

Overall, although the latter three limitations leave room for future improvement, they are common across chess-related literature and are not crucial for answering the research questions.

Most importantly, a methodological flaw was identified after the analysis was completed. The mRMR feature selection, as well as the GLMM-based tuning of the time segmentation parameters ($X$, $Y$, $T$ and $U$), was performed on the full dataset prior to cross-validation. As a result, outcome information from the test participants influenced which features were selected, introducing data leakage. Hence, the reported prediction accuracies are optimistic in respect to unseen participants, representing an upper bound. When mRMR selection was instead repeated within each training fold, the accuracy of the Puzzle Agnostic model dropped from 70.7\% to 58.4\%. Nevertheless, the main contribution of this work is the two-stage human model of puzzle solving success rather than individual accuracies. The model is consistent with prior neurological findings, connecting prior chess cognition theory, and remains a valid foundation for future work.

\subsection{Future Work}
A primary direction for future work is improved feature extraction. The integration of time domain beyond time segmentation can eliminate the need for odd-ratio based tuning, removing the linearity and independence bias. This can be done explicitly by the addition of Hjorth parameters \cite{HJORTH1970306} or implicitly by Short-Time Fourier \cite{STFT} or Wavelet Transforms \cite{wavelet} instead of Multitaper. Furthermore, the use of connectivity / spatial features between channels remains untouched by this work. Moreover, a deeper investigation into Difference features, especially on expressive difference metrics, could yield improved results. Additionally, the presented machine learning pipeline can be expanded by performing feature selection during model creation using Recursive Feature Elimination (RFE) \cite{guyon2002gene} or Univariate feature selection. Other classical models like Hidden Markov Models (HMM), which have shown promising results in the EEG domain \cite{song2019multitaper}, can be explored.  

A second avenue involves deep learning approaches. Both for feature extraction, such as EEGPT \cite{NEURIPS2024_4540d267} and in prediction models, such as recurrent neural networks or transformers for time domain incorporation. These methods would certainly improve the accuracy of predictions, at the cost of interpretability.

\section{Conclusion}
 Despite the limitations, our study effectively examined the feasibility of EEG-based prediction for chess puzzle outcome. Providing significant contribution to the field of HCI consisting of 3 main points. Firstly, our results demonstrate EEG's ability to predict per-task outcomes in complex multi-step environments. This was achieved through the inclusion of intermediate-level players and a consolidated set of EEG channels, facilitating application to real-world scenarios, which are likely to contain continuous skill levels rather than only novice and expert extremes. This also supports a shift towards consumer-level hardware with greater potential for integration.
 
 Secondly, using novel methods of defining feature importance, mRMR, GLMM, and SHAP contribution analysis demonstrated the superiority of Difference features (derived from comparing task- to rest-state EEG) over Task-only features. In addition, the T7-alpha pattern was revealed as the main descriptor of puzzle solving success, lending strong support to chunk theory and a larger visual span in expert players. Further aided by the negative correlation with delta frequencies, highlighting the subconscious nature of successful puzzle solving.
 
 Thirdly, the combination of the feature importance results with prior cognition literature allowed for the creation of a human model of puzzle solving success. Rather than representing puzzle solving as dependent on a single cognitive process, the proposed model distinguishes between an initial stage associated with expertise allowing for long-term memory recall driven search, and a final stage associated with subconscious evaluation of the planned move. This acts as the foundation for a generalisable model of multi-step cognition, grounded in linking interpretable EEG features to established theories of chess cognition. To validate and expand upon this foundation, further work should apply the model to other multi-step cognitive domains, such as driving, cooking, surgery, and air traffic control, making use of virtual reality to create self-contained, representative environments. This would allow the generalisability of the model beyond chess to be assessed. Alternatively, the chess domain can be retained while focusing on greater neurological interpretation through EEG source imaging using a wider range of electrodes. Moreover, future work could expand beyond checkmate puzzles to encompass full games.
 
Overall, our contributions aid the development of EEG-based error anticipation mechanisms to reduce human error. In addition, they support the creation of automated skill assessment based on brain activity in sample tasks, offering an additional metric of qualification within a field. Moreover, neurofeedback intervention could aim to amplify specific multi-step decision-making patterns in order to increase human performance, pushing the field of multi-step EEG-based cognition forward.

\bibliographystyle{IEEEtran}
\bibliography{sample-base}

\onecolumn
\raggedbottom
\appendices

\section{Chess Puzzles}
\begin{table}[H]
    \centering
\caption{Information about each individual chess puzzle. $^1$ means the puzzle was removed from the final dataset. Puzzle difficult was taken from the official Lichess.com rating. $^2$ means to explicit puzzle difficulty rating was given for that puzzle, the value shown was interpolated based on similar puzzles in its category. The Spearman correlation between the percentage solved in our study and Lichess.com puzzle difficulty was $-0.73$ with a p-value of $\approx 0.000$.}
    \label{chess_puzzle_table}
    \rowcolors{2}{gray!15}{white} 
    \begin{tabular}{ccccc}
    \toprule
        \textbf{Puzzle Number} & \textbf{Lichess ID} & \textbf{$N$ Moves} & \textbf{Percentage Solved} & \textbf{Difficulty}\\ 
        \midrule
        Test$^1$ & \href{https://lichess.org/training/H3nsw}{H3nsw} & 1 & 76\% & 1072\\
        1 & \href{https://lichess.org/study/4DIBmnIU/jJoIEWAr}{jJoIEWAr} & 1 & 43\% & 1721\\
        2 & \href{https://lichess.org/study/4DIBmnIU/T0t5Ft5u}{T0t5Ft5u} & 1 & 52\% &1659\\
        3 & \href{https://lichess.org/study/4DIBmnIU/gm082G29}{gm082G29} & 1 & 43\% &1593\\
        4 & \href{https://lichess.org/study/4DIBmnIU/sgNh3vno}{sgNh3vno} & 1 & 62\% &1408\\
        5 & \href{https://lichess.org/study/4DIBmnIU/J9IXkrIe}{J9IXkrIe} & 1 & 43\% &1812\\
        6 & \href{https://lichess.org/study/4DIBmnIU/twPmwZnf}{twPmwZnf} & 1 & 38\% &1940\\
        7 & \href{https://lichess.org/training/n9xZe}{n9xZe} & 2 & 76\% &1317\\
        8 & \href{https://lichess.org/training/Dg1eK}{Dg1eK} & 2 & 71\% &1383\\
        9 & \href{https://lichess.org/training/kQQCx}{kQQCx} & 2 & 67\% &1522\\
        10 & \href{https://lichess.org/training/a8A1x}{a8A1x} & 2 & 57\% &1732\\
        11 & \href{https://lichess.org/training/G2uIw}{G2uIw} & 2 & 62\% &1484\\
        12 & \href{https://lichess.org/training/tkIfx}{tkIfx} & 3 & 43\% &1564\\
        13 & \href{https://lichess.org/training/hMXTA}{hMXTA} & 3 & 86\% &1510\\
        14 & \href{https://lichess.org/training/wGDfT}{wGDfT} & 4 & 55\% &1340\\
        15 & \href{https://lichess.org/training/2eHYb}{2eHYb} & 4 & 80\% &1434\\
        16 & \href{https://lichess.org/training/5qFMq}{5qFMq} & 4 & 50\% &1447\\
        17 & \href{https://lichess.org/study/vaxs9TH5/o8XJxezo}{o8XJxezo} & 3 & 5\% &2065$^2$\\
        18 & \href{https://lichess.org/training/E9Hod}{E9Hod} & 5 & 45\% &1475\\
        19 & \href{https://lichess.org/training/iZTfc}{iZTfc} & 5 & 30\% &1826\\
        20 & \href{https://lichess.org/training/r8YXR}{r8YXR} & 5 & 55\% &1384\\
        21 & \href{https://lichess.org/training/ORJOV}{ORJOV} & 5 & 45\% &1560\\
        22$^1$ & \href{https://lichess.org/study/vaxs9TH5/zBmQC9mx}{zBmQC9mx} & 2 & 0\% & 2120$^2$\\
    \bottomrule
    \end{tabular}
\end{table}

\section{Data Cleaning Examples}

\section{Classifier Comparison}
\begin{table}[H]
\centering
\caption{Comparison of classifiers for EEG feature-based prediction}
\label{tab:classifier_comparison}
\renewcommand{\arraystretch}{1.2}
\rowcolors{2}{gray!15}{white}
\begin{tabular}{p{2.5cm} p{5.5cm} p{6.5cm}}
\toprule
\textbf{Classifier} & \textbf{Advantages} & \textbf{Disadvantages} \\
\midrule

Logistic Regression (LR)&
Logistic Regression has strong inbuilt inference by assigning coefficient values to each feature. Furthermore, it uses the same structure as GLMM, benefiting from its use in time segmentation hyperparameter tuning. &
The application of logistic regression is limited to a linearly separable feature space. In addition, multicollinearity of EEG features could negatively impact the coefficients chosen by the model, resulting in incorrect inference of importance. However, SHAP contribution analysis aims to remedy this potential issue. \\

Support Vector Machines (SVM) \cite{gunn1998support} &
SVMs perform well on high-dimensional data. In addition, utilizing different kernel functions, SVMs can capture nonlinear relations in EEG.  &
The suitability of SVMs to the data depends highly on the kernel used.  Moreover, SVM portray hypersensitivity to C and gamma hyperparameters, leading to overfitting.\\

Random Forest (RF) \cite{Breiman2001} &
RF can handle non-linear relations in the data. Moreover, the model is robust to outliers and noise, which is common in EEG features. &
The performance of RF is very sensitive to the chosen depth, often resulting in overfitting. Furthermore, RF only allows for step functions. Therefore, extrapolating a feature beyond its minimum or maximum keeps the prediction fixed at a constant value.  \\

Gaussian Naive Bayes (NB) &
NB has shown to be effective on small datasets while being able to handle high-dimensional features &
The model assumes the independence of features, which the EEG data of nearby electrodes violates. Furthermore, the model operates under the assumption that the data is normally distributed. This is aided by the use of a log transform in the feature extraction process. \\

K-Nearest Neighbour (KNN) \cite{KNN}&
KNNs are non-parametric, which allows the capturing of complex patterns in EEG data. Furthermore, they provide strong interpretability and potential for generalisation. &
The performance of KNN is highly dependent on the choice of K. Moreover, KNNs struggle with extrapolation of data, which may be critical when processing outliers in EEG data \\

LightGBM \cite{lightGBM} &
LightGBM splits the tree leaf-wise, which has been shown to result in higher accuracy when compared to other boosting methods.  &
The leaf-wise splitting approach, combined with smaller datasets, can cause the model to overfit. \\

\bottomrule
\end{tabular}
\end{table}

\clearpage
\section{Hyperparameters}
\begin{table}[H]
    \centering
\caption{Best Hyperparameter found during grid search for Puzzle Agnostic and Puzzle Informed models trained on all data and used for SHAP contribution analysis.}
    \label{tab:hp_agnostic_informed}
    \rowcolors{2}{gray!15}{white}
    \begin{tabular}{ccc}
    \toprule
       \textbf{Model Type}  & \textbf{Classifier} & \textbf{Hyperparameters}\\
    \midrule
         Puzzle Agnostic & LR & \textbf{Solver}: 'liblinear', \textbf{Penalty}: 'l2', \textbf{C}: 0.01\\
         Puzzle Informed & LR & \textbf{Solver}: 'saga', \textbf{Penalty}: 'l2', \textbf{C}: 0.01\\
    \bottomrule
    \end{tabular}
\end{table}

\begin{table}[H]
    \centering
\caption{Best Hyperparameter found during grid search for individually trained puzzles using a LR classifier used for SHAP contribution analysis. $^{[1]}$ Puzzle 17 contained only one successful solve sample, making CV training impractical. Therefore, a most common class predictor was used instead.}
    \label{tab:hp_driven}
    \rowcolors{2}{gray!15}{white}
    \begin{tabular}{cc}
    \toprule
       \textbf{Puzzle Number}  & \textbf{Hyperparameters}\\
    \midrule
 1 & \textbf{Solver}: liblinear, \textbf{Penalty}: l2, \textbf{C}: 0.01\\
 2 & \textbf{Solver}: saga, \textbf{Penalty}: l1, \textbf{C}: 10\\
 3 & \textbf{Solver}: liblinear, \textbf{Penalty}: l2, \textbf{C}: 0.01\\
 4 & \textbf{Solver}: saga, \textbf{Penalty}: l1, \textbf{C}: 0.01\\
 5 & \textbf{Solver}: saga, \textbf{Penalty}: l2, \textbf{C}: 1\\
 6 & \textbf{Solver}: liblinear, \textbf{Penalty}: l1, \textbf{C}: 0.01\\
 7 & \textbf{Solver}: saga, \textbf{Penalty}: l2, \textbf{C}: 1\\
 8 & \textbf{Solver}: saga, \textbf{Penalty}: l1, \textbf{C}: 0.01\\
 9 & \textbf{Solver}: saga, \textbf{Penalty}: l2, \textbf{C}: 1\\
10 & \textbf{Solver}: saga, \textbf{Penalty}: l2, \textbf{C}: 1\\
11 & \textbf{Solver}: liblinear, \textbf{Penalty}: l2, \textbf{C}: 10\\
12 & \textbf{Solver}: liblinear, \textbf{Penalty}: l1, \textbf{C}: 0.01\\
13 & \textbf{Solver}: saga, \textbf{Penalty}: l1, \textbf{C}: 0.01\\
14 & \textbf{Solver}: saga, \textbf{Penalty}: l1, \textbf{C}: 0.1\\
15 & \textbf{Solver}: saga, \textbf{Penalty}: l1, \textbf{C}: 10\\
16 & \textbf{Solver}: saga, \textbf{Penalty}: l2, \textbf{C}: 1\\
17$^{[1]}$ & Training Skipped\\
18 & \textbf{Solver}: liblinear, \textbf{Penalty}: l1, \textbf{C}: 0.01\\
19 & \textbf{Solver}: liblinear, \textbf{Penalty}: l2, \textbf{C}: 0.01\\
20 & \textbf{Solver}: saga, \textbf{Penalty}: l1, \textbf{C}: 10\\
21 & \textbf{Solver}: saga, \textbf{Penalty}: l2, \textbf{C}: 1\\
    \bottomrule
    \end{tabular}
\end{table}

\clearpage
\section{Cumulative SHAP contribution Graphs}
\begin{figure}[H]
    \centering
    \includegraphics[width=1\linewidth]{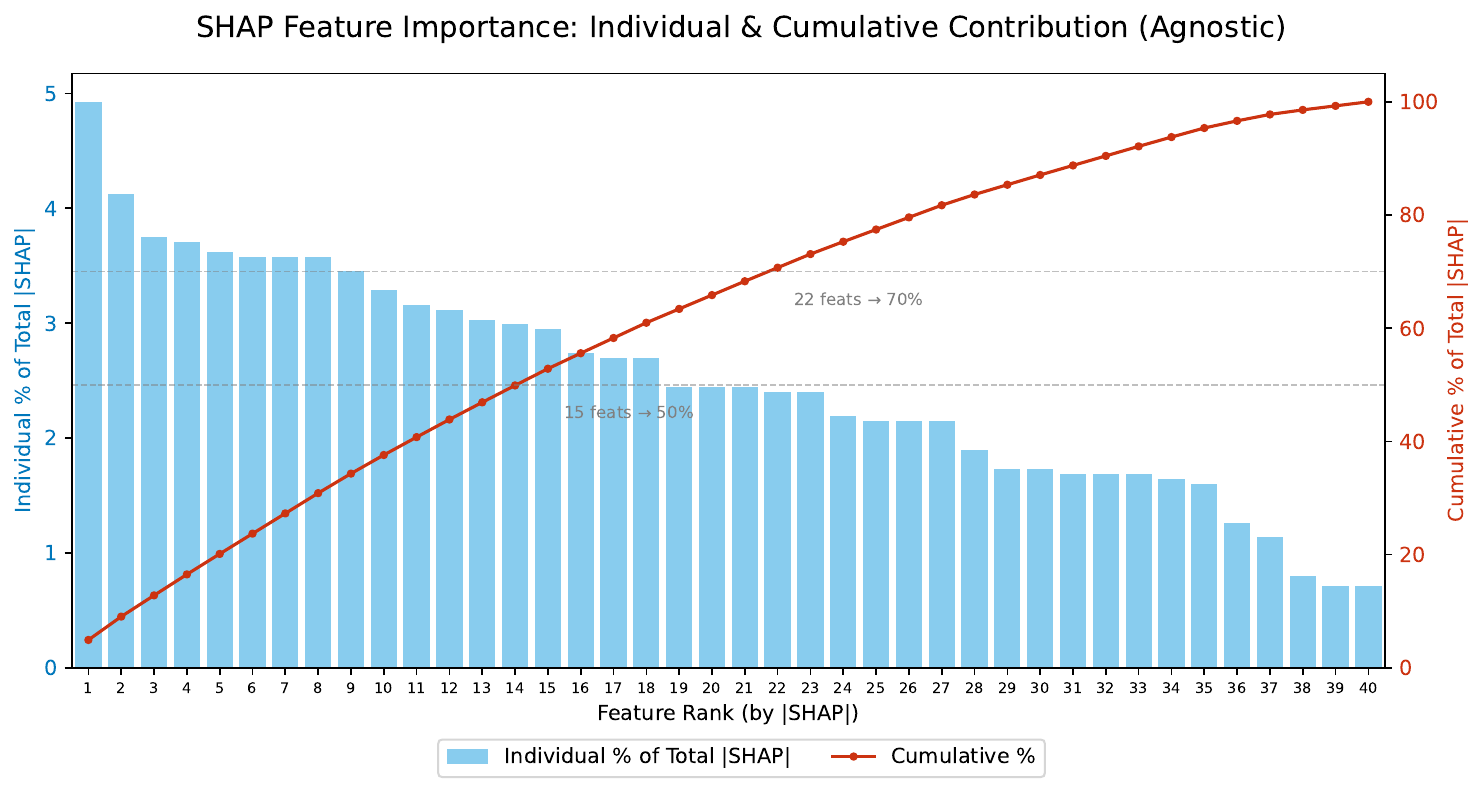}
    \caption{Cumulative SHAP contribution across the 40 features of the Puzzle Agnostic model.}
    \label{fig:cum_shap_ag}
\end{figure}

\begin{figure}[H]
    \centering
    \includegraphics[width=1\linewidth]{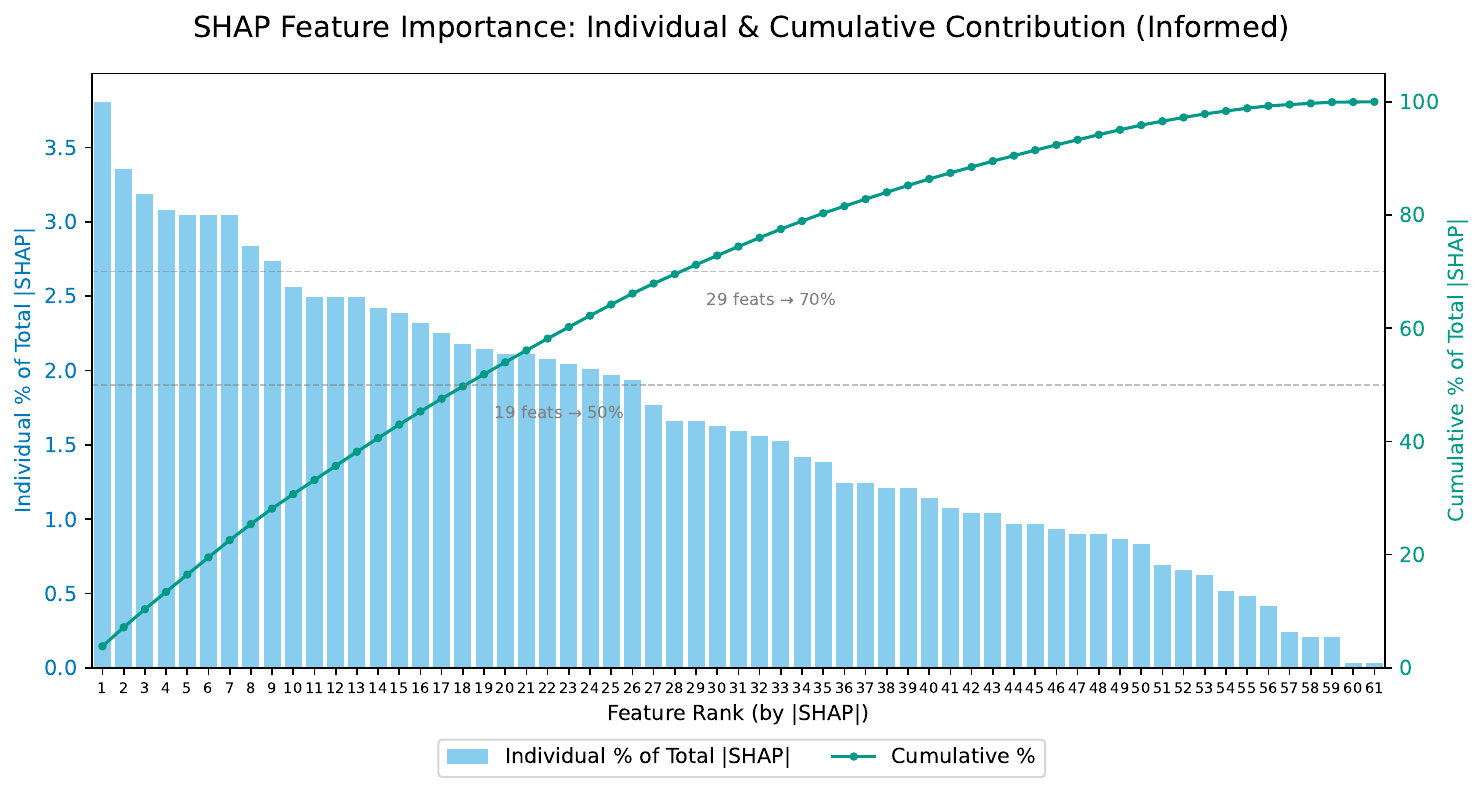}
    \caption{Cumulative SHAP contribution across the 61 features of the Puzzle Informed model.}
    \label{fig:cum_shap_in}
\end{figure}

\clearpage
\section{Per-Puzzle Trained SHAP Contribution}
\begin{table}[H]
\centering
\caption{Top-5 SHAP Contributing features for each individually trained puzzle using LR trained on All feature set.}
\label{tab:longtable}
\footnotesize
\begin{minipage}[t]{0.49\textwidth}
\centering
\begin{tabular}{l l r}
\toprule
Puzzle & Feature Name & Mean Abs. SHAP Value \\
\midrule
\multirow{5}{*}{1} & (DF) (FULL) T7 \ensuremath{\delta} std & 0.049 \\
 & (DF) (l2) T7 \ensuremath{\beta_{1}} min & 0.033 \\
 & (DF) (l2) F4 \ensuremath{\gamma_{1}} min & 0.030 \\
 & (DF) (f16) O2 \ensuremath{\beta_{1}} max & 0.029 \\
 & (DF) (l2) F3 \ensuremath{\theta} min & 0.029 \\
\midrule
\multirow{5}{*}{2} & (TF) (l2) F3 \ensuremath{\gamma_{0}} mean & 1.666 \\
 & (DF) (l2) T7 \ensuremath{\beta_{1}} min & 1.035 \\
 & (DF) (l2) P7 \ensuremath{\gamma_{1}} min & 1.023 \\
 & (TF) (FULL) F3 \ensuremath{\alpha_{1}} max & 0.738 \\
 & (DF) (l2u1) O2 \ensuremath{\beta_{0}} std & 0.558 \\
\midrule
\multirow{5}{*}{3} & (DF) (f16) O2 \ensuremath{\beta_{0}} mean & 0.032 \\
 & (TF) (f30) T7 \ensuremath{\alpha_{0}} max & 0.026 \\
 & (DF) (FULL) O1 \ensuremath{\gamma_{1}} max & 0.026 \\
 & (DF) (l2) O1 \ensuremath{\gamma_{0}} mean & 0.025 \\
 & (TF) (FULL) F3 \ensuremath{\alpha_{1}} max & 0.024 \\
\midrule
\multirow{1}{*}{4} & No measurable contribution\\
\midrule
\multirow{5}{*}{5} & (DF) (f16) P7 \ensuremath{\beta_{0}} mean & 0.646 \\
 & (DF) (FULL) T7 \ensuremath{\delta} std & 0.633 \\
 & (TF) (l10u1) P4 \ensuremath{\beta_{0}} min & 0.508 \\
 & (DF) (f16) F4 \ensuremath{\beta_{1}} mean & 0.489 \\
 & (TF) (l10u1) F4 \ensuremath{\theta} min & 0.388 \\
\midrule
\multirow{1}{*}{6} & No measurable contribution\\
\midrule
\multirow{5}{*}{7} & (DF) (f16) P8 \ensuremath{\gamma_{0}} mean & 0.481 \\
 & (DF) (f16) T7 \ensuremath{\beta_{1}} min & 0.468 \\
 & (DF) (f16) P8 \ensuremath{\gamma_{1}} mean & 0.428 \\
 & (DF) (f16) F4 \ensuremath{\beta_{1}} mean & 0.324 \\
 & (DF) (l2) P7 \ensuremath{\delta} min & 0.242 \\
\midrule
\multirow{1}{*}{8} & No measurable contribution\\
\midrule
\multirow{5}{*}{9} & (DF) (f16) P7 \ensuremath{\beta_{0}} mean & 0.824 \\
 & (DF) (l2) P4 \ensuremath{\gamma_{1}} min & 0.429 \\
 & (TF) (FULL) P4 \ensuremath{\delta} max & 0.392 \\
 & (TF) (l2) F3 \ensuremath{\gamma_{0}} mean & 0.371 \\
 & (TF) (FULL) F3 \ensuremath{\alpha_{1}} max & 0.369 \\
\midrule
\multirow{5}{*}{10} & (DF) (l2) P4 \ensuremath{\gamma_{1}} min & 0.435 \\
 & (DF) (l2) P8 \ensuremath{\delta} min & 0.415 \\
 & (DF) (l2) T7 \ensuremath{\delta} mean & 0.350 \\
 & (DF) (l2) P8 \ensuremath{\delta} mean & 0.339 \\
 & (DF) (f16) P7 \ensuremath{\beta_{1}} max & 0.323 \\
\midrule
\multirow{5}{*}{11} & (DF) (f16) T7 \ensuremath{\beta_{1}} min & 1.115 \\
 & (DF) (l2) O2 \ensuremath{\beta_{0}} std & 0.904 \\
 & (DF) (l2u1) O2 \ensuremath{\beta_{0}} std & 0.904 \\
 & (DF) (l2) T7 \ensuremath{\beta_{1}} min & 0.788 \\
 & (DF) (l2) T7 \ensuremath{\delta} mean & 0.701 \\
\bottomrule
\end{tabular}
\end{minipage}\hfill
\begin{minipage}[t]{0.49\textwidth}
\centering
\begin{tabular}{l l r}
\toprule
Puzzle & Feature Name & Mean Abs. SHAP Value \\
\midrule
\multirow{1}{*}{12} & No measurable contribution\\
\midrule
\multirow{1}{*}{13} & No measurable contribution\\
\midrule
\multirow{1}{*}{14} & No measurable contribution\\
\midrule
\multirow{5}{*}{15} & (DF) (f16) T7 \ensuremath{\beta_{1}} min & 2.077 \\
 & (DF) (FULL) O1 \ensuremath{\gamma_{1}} mean & 0.936 \\
 & (DF) (l2) O1 \ensuremath{\gamma_{1}} mean & 0.806 \\
 & (DF) (l2) P7 \ensuremath{\gamma_{1}} min & 0.658 \\
 & (DF) (f16) O2 \ensuremath{\beta_{0}} mean & 0.463 \\
\midrule
\multirow{5}{*}{16} & (DF) (l2u1) T7 \ensuremath{\alpha_{1}} max & 0.850 \\
 & (TF) (l10u1) P4 \ensuremath{\beta_{0}} min & 0.815 \\
 & (DF) (l2) F3 \ensuremath{\theta} min & 0.626 \\
 & (TF) (f30) T7 \ensuremath{\alpha_{0}} max & 0.580 \\
 & (DF) (l2) O2 \ensuremath{\theta} min & 0.393 \\
\midrule
\multirow{1}{*}{17} & No measurable contribution\\
\midrule
\multirow{1}{*}{18} & No measurable contribution\\
\midrule
\multirow{5}{*}{19} & (DF) (l2) T7 \ensuremath{\delta} min & 0.030 \\
 & (DF) (FULL) T7 \ensuremath{\alpha_{1}} max & 0.030 \\
 & (DF) (l2) F3 \ensuremath{\theta} min & 0.028 \\
 & (DF) (f16) T7 \ensuremath{\alpha_{1}} max & 0.028 \\
 & (DF) (l2) P8 \ensuremath{\delta} min & 0.027 \\
\midrule
\multirow{5}{*}{20} & (DF) (l2u1) T7 \ensuremath{\alpha_{1}} max & 1.449 \\
 & (TF) (FULL) F3 \ensuremath{\alpha_{1}} max & 1.389 \\
 & (DF) (l2) P7 \ensuremath{\gamma_{1}} min & 1.324 \\
 & (DF) (l2u1) O2 \ensuremath{\beta_{0}} std & 0.753 \\
 & (DF) (l2) O2 \ensuremath{\beta_{0}} std & 0.753 \\
\midrule
\multirow{5}{*}{21} & (DF) (l2u1) T7 \ensuremath{\alpha_{1}} max & 0.535 \\
 & (DF) (FULL) O1 \ensuremath{\alpha_{1}} std & 0.490 \\
 & (DF) (f16) T7 \ensuremath{\alpha_{1}} max & 0.475 \\
 & (DF) (l2) P8 \ensuremath{\delta} mean & 0.395 \\
 & (DF) (l2) P8 \ensuremath{\delta} min & 0.375 \\
\bottomrule
\end{tabular}
\end{minipage}
\end{table}

\end{document}